\pdfoutput=1
\PassOptionsToPackage{dvipsnames}{xcolor}

\documentclass{article}

\usepackage[eandd,final]{neurips_2026}

\usepackage{booktabs}
\usepackage[T1]{fontenc}
\usepackage[utf8]{inputenc}
\usepackage{hyperref}
\usepackage{url}
\usepackage{xurl}
\usepackage{microtype}
\usepackage{inconsolata}

\usepackage{graphicx}
\usepackage{amsmath}
\usepackage{amssymb}
\usepackage{bm}
\usepackage{subcaption}
\usepackage{multirow}
\usepackage{array}
\usepackage{tabularx}
\usepackage{enumitem}
\usepackage{colortbl}
\usepackage{xspace}
\usepackage{listings}
\usepackage{placeins}
\usepackage{wrapfig}

\usepackage[most, breakable, skins]{tcolorbox}
\usepackage{xcolor}
\usepackage{pifont}
\usepackage{tikz}

\usetikzlibrary{arrows.meta,positioning,calc,shapes.geometric,fit,backgrounds}
\usepackage{fontawesome5}

\definecolor{ababcol}{HTML}{F14738}
\definecolor{myhailuo2}{HTML}{F97669}
\definecolor{querycol}{HTML}{7964E8}
\definecolor{goldanswercol}{HTML}{FFB43B}
\definecolor{otherscol}{HTML}{FC5BCF}
\definecolor{myhailuo3light}{HTML}{FFA9FA}
\definecolor{myhailuo1dark}{HTML}{FC8900}
\definecolor{myhailuo2dark}{HTML}{F14738}
\definecolor{myhailuo3dark}{HTML}{D12AAA}
\definecolor{myhailuo4dark}{HTML}{4C4DC2}

\definecolor{myhailuo1}{HTML}{FFB43B}
\definecolor{myhailuo2}{HTML}{F97669}
\definecolor{myhailuo3}{HTML}{FC5BCF}
\definecolor{myhailuo4}{HTML}{7964E8}

\definecolor{myhailuo1light}{HTML}{FFD085}
\definecolor{myhailuo2light}{HTML}{FFA19F}
\definecolor{myhailuo3light}{HTML}{FFA9FA}
\definecolor{myhailuo4light}{HTML}{BDACFB}

\colorlet{myorange}{Orange!20}
\colorlet{mygreen}{LimeGreen!25}
\colorlet{myyellow}{Yellow!30}
\colorlet{myblue}{CornflowerBlue!25}
\colorlet{mybrown}{RawSienna!25}
\colorlet{mypurple}{Orchid!25}
\colorlet{myred}{Red!60}
\colorlet{myorangefull}{YellowOrange!60}
\colorlet{mybrownfull}{RawSienna!60}

\colorlet{myorangethick}{Orange!40}
\colorlet{mygreenthick}{LimeGreen!50}
\colorlet{myyellowthick}{Yellow!60}
\colorlet{mybluethick}{CornflowerBlue!50}

\tcbset{
    showcase/.style={
        fonttitle=\large,
        colback=white!20,  
        colframe=black,   
        coltitle=white,   
        boxrule=0.5mm,    
        arc=2mm,          
        outer arc=2mm,    
        left=1mm,         
        right=1mm,        
        top=1mm,          
        bottom=1mm,       
        width=\textwidth, 
        before skip=0.1pt,
        after skip=0.1pt,
    },
    context/.style={
        fontupper=\scriptsize,
        fonttitle=\large,
        colframe=querycol,     
        coltitle=white,   
        colback=white,    
        boxrule=0.3mm,    
        arc=2mm,          
        outer arc=2mm,    
        left=1mm,         
        right=1mm,        
        top=1mm,          
        bottom=1mm,       
        before skip=1pt,
        after skip=0.1pt, 
    },
    query/.style={
        fontupper=\scriptsize,
        fontlower=\scriptsize,
        colframe=querycol,     
        coltitle=white,   
        colback=white,    
        boxrule=0.1mm,    
        arc=2mm,          
        outer arc=2mm,    
        left=1mm,         
        right=1mm,        
        top=1mm,          
        bottom=1mm,       
        before skip=1pt,
        after skip=0.1pt,
    },
    abab/.style={
        fontupper=\scriptsize,
        fonttitle=,
        colframe=ababcol, 
        coltitle=white,   
        boxrule=0.5mm,    
        arc=2mm,          
        outer arc=2mm,    
        left=1mm,         
        right=1mm,        
        top=1mm,          
        bottom=1mm,       
        width=0.33\textwidth, 
        before skip=0.1pt,
        after skip=0.1pt, 
    },
    others/.style={
        fontupper=\scriptsize,
        colframe=myhailuo3light, 
        coltitle=white,
        boxrule=0.5mm,    
        arc=2mm,          
        outer arc=2mm,    
        left=1mm,         
        right=1mm,        
        top=1mm,          
        bottom=1mm,       
        width=0.33\textwidth, 
        before skip=0.1pt,
        after skip=0.1pt, 
    },
    goldanswer/.style={
        fontupper=\scriptsize,
        colframe=goldanswercol,     
        coltitle=white,   
        boxrule=0.5mm,    
        arc=2mm,          
        outer arc=2mm,    
        left=1mm,         
        right=1mm,        
        top=1mm,          
        bottom=1mm,       
        width=0.33\textwidth, 
        before skip=0.1pt,
        after skip=0.1pt, 
    },
}

\newcommand{\benchmark}{VeriScope\xspace}

\definecolor{TopColor}{HTML}{E3F2FD}
\definecolor{MidColor}{HTML}{FFF3E0}
\definecolor{LowColor}{HTML}{FFEBEE}
\definecolor{HeaderColor}{gray}{.85}
\definecolor{TaskBoxBG}{HTML}{F7FAFC}
\definecolor{TaskBoxFrame}{HTML}{A9C2CC}
\definecolor{TaskBoxTitle}{HTML}{24566B}
\definecolor{TaskWarm}{HTML}{B45309}
\definecolor{TaskCool}{HTML}{1D4ED8}
\definecolor{RobustHeader}{HTML}{EAF1F8}
\definecolor{RobustCheck}{HTML}{F4F8FC}
\definecolor{RobustTakeaway}{HTML}{EAF7EF}
\definecolor{RobustTakeText}{HTML}{166534}
\definecolor{LevelHeader}{HTML}{EAF1F8}
\definecolor{LevelOne}{HTML}{F0F9FF}
\definecolor{LevelTwo}{HTML}{F0FDF4}
\definecolor{LevelThree}{HTML}{FFF7ED}
\definecolor{LevelFour}{HTML}{FEF2F2}
\definecolor{LevelFive}{HTML}{F5F3FF}
\definecolor{JudgeHeader}{HTML}{EAF1F8}
\definecolor{JudgeRTL}{HTML}{EFF6FF}
\definecolor{JudgeArtifact}{HTML}{F0FDF4}
\arrayrulecolor{black}

\lstdefinelanguage{Verilog}{
  morekeywords={module, endmodule, input, output, inout, wire, reg, assign, always, begin, end, if, else, case, endcase, posedge, negedge, parameter, localparam, integer, genvar, generate, endgenerate, for, initial},
  sensitive=true,
  morecomment=[l]{//},
  morecomment=[s]{/*}{*/},
  morestring=[b]",
}
\title{\benchmark: Measuring Verification-Ready Verilog Artifacts}

\author{%
  Wei Zhang$^{1,2}$ \quad Jian Yang$^{1,*}$ \quad Jiajun Wu$^{1}$ \quad Junhang Cheng$^{1}$\\ \textbf{Chufan He$^{3}$ \quad Yihang Lou$^{4}$ \quad Xianglong Liu$^{1}$}\\ {\small $^{1}$Beihang University \quad $^{2}$IQuest Research \quad $^{3}$Shanghai Jiao Tong University \quad $^{4}$Peking University}\\   $^{*}$Corresponding author\\ \texttt{zwpride@buaa.edu.cn}
}

\begin{document}
\maketitle
\raggedbottom

\begin{abstract}
Large language models (LLMs) are increasingly used in hardware-oriented coding workflows, yet open resources for evaluating first-pass RTL beyond execution remain limited. We present \benchmark, an open benchmark and evaluation suite of \textbf{568 problems} spanning basic combinational gates through module-level designs and a 95-task L4+ top-end slice (92 L4 system tasks plus 3 L5 stress tests). A developer agent receives a natural-language task brief, returns a single RTL draft, and that artifact is evaluated through objective execution plus RTL-level and artifact-level review incorporating waveform and circuit evidence. Across \textbf{26 public models} plus two 32B calibration baselines, the best systems reach about 84/100 combined score on the full benchmark but drop to the high 70s on L3--L4+. The 60/40 combined leaderboard largely tracks functional execution (Spearman 0.998 with a functional-only ranking), while artifact scores are most useful as a post-simulation screening signal: 29.6\% of L3--L4+ simulation-passing submissions receive artifact score below 6 and therefore need additional verification evidence. A 100-sample manual taxonomy of such disagreements finds \textbf{70\%} testbench coverage gaps, \textbf{12\%} real RTL defects, and \textbf{18\%} judge hallucinations (Wilson 95\% intervals reported in the analysis), showing that artifact review surfaces both under-tested passes and model defects, but should not be treated as a standalone leaderboard refinement.
\end{abstract}

\section{Introduction}

Large language models (LLMs) are now evaluated as code-writing agents on benchmarks such as HumanEval~\citep{humaneval} and SWE-bench~\citep{swebench}, alongside broader advances in code models~\citep{iquest_coder_v1,yang2025code,qwen25coder,deepseek_coder}. Verilog, the dominant hardware description language (HDL) for digital circuit design, adds a different failure surface: an executable RTL draft can still fail synthesis, lint, waveform inspection, or structural review. In the first-pass agent setting we study, an agent receives a natural-language task brief, produces an RTL draft, and that artifact is immediately compiled, simulated, and inspected before entering downstream verification. What current models can do in this setting, and which generated artifacts warrant further verification rather than only passing bundled tests, remain open questions.

Existing benchmarks leave three aspects of this setting under-tested.
\textbf{(1)~Limited scale and diversity.} VerilogEval~\citep{verilogeval} contains 156~problems primarily covering basic combinational and sequential logic. The original RTLLM~\citep{rtllm} release includes 29~designs (its later v2 release expands to 50). These benchmarks use different task scopes and do not supply the five-level artifact-review protocol studied here.
\textbf{(2)~Narrow evaluation metrics.} Functional pass/fail is central to many benchmarks, but prior work such as RTLLM also evaluates synthesis and design quality. Our complementary focus is artifact-grounded review: waveform and circuit evidence can expose limited test coverage or structural concerns that a simulation pass alone cannot establish.
\textbf{(3)~First-pass artifact setting.} We isolate a first-pass regime in which a single draft is executed and inspected before further verification. Unlike iterative compiler-feedback workflows such as AutoChip~\citep{autochip}, this protocol holds generation to one attempt and adds waveform and circuit evidence to post-generation review. We introduce \benchmark (\textbf{Veri}log \textbf{Scope}), an open benchmark and evaluation suite for first-pass Verilog workflows. We use \emph{verification-ready} narrowly: a draft has enough compile, simulation, RTL, waveform, and schematic evidence to justify downstream verification (formal/regression/lint/synth-QoR), not a guarantee of passing those stages. We make three contributions.

\begin{itemize}[leftmargin=*,nosep]
\item \textbf{Open hierarchical benchmark}: 568~problems across five levels (\autoref{tab:level_overview}); the three-task expert L5 slice is a pilot stress-test sample, merged into L4+ for all quantitative tier claims.
\item \textbf{Artifact-aware evaluation as per-problem diagnostic}: Icarus execution + RTL-level code judge + vision-language artifact judge over waveforms and Yosys schematics. The 60/40 leaderboard is execution-dominated by design (Spearman 0.998 with functional-only); conditioned on simulation success, the artifact judge flags 29.6\% of L3--L4+ submissions as needing additional verification evidence and changes the conditional-quality ordering (\textsc{qual}$_{\text{cond}}$, \autoref{tab:qual_cond}).
\item \textbf{Validation and robustness checks}: 26~public models + two 32B calibration baselines, a sharp L3-to-L4+ cliff, artifact quality associated with synthesis/lint outcomes; supported by 320-artifact three-expert re-annotation, two additional VLM judges (Qwen3-VL~\citep{qwen3_vl} and Gemma-3-27B-IT~\citep{gemma3}), score-stream/cap ablations, Yosys/Verilator checks on 5{,}299 sim-passing artifacts, and a 100-sample taxonomy (70/12/18\% coverage-gap/defect/hallucination).
\end{itemize}

\begin{figure*}[t]
\centering
\includegraphics[width=1.0\textwidth]{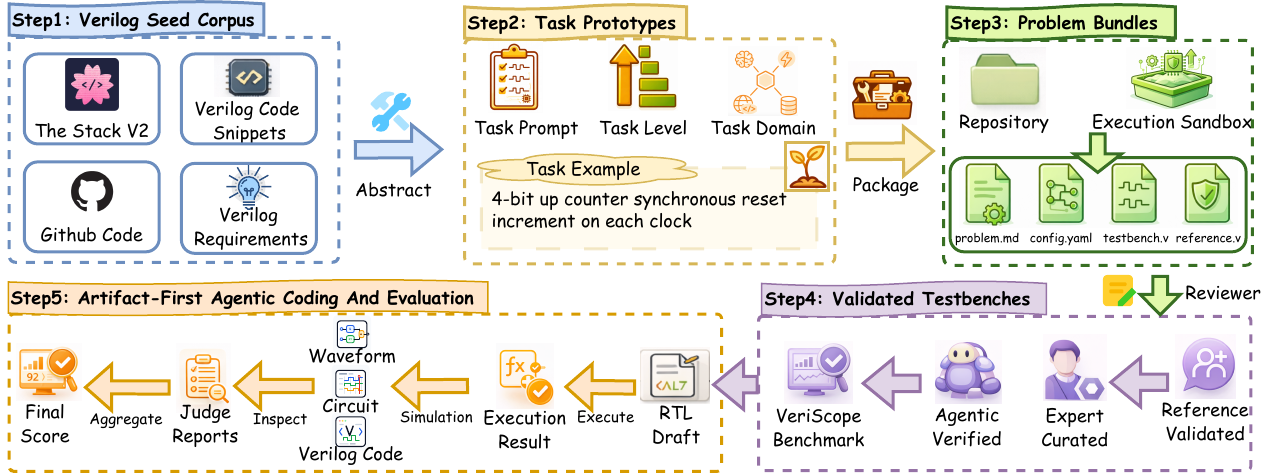}
\caption{\benchmark\ framework. Steps 1--4 construct validated bundles from Verilog seeds via reference, expert, and agent-based checks; Step 5 evaluates generated RTL through execution, multi-modal evidence, and score aggregation.}
\label{fig:pipeline}
\end{figure*}

\section{\benchmark: Open Benchmark Design}
\label{sec:benchmark}

\begin{figure*}[t]
\centering
\resizebox{1.0\textwidth}{!}{\includegraphics{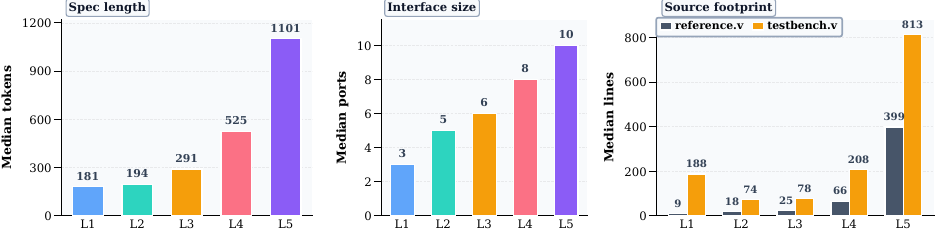}}
\caption{Benchmark complexity grows structurally with difficulty level: median spec length (\texttt{cl100k\_base} tokens), median port count, and median \texttt{reference.v}/\texttt{testbench.v} line count.}
\label{fig:benchmark_bundle_stats}
\end{figure*}

\textbf{Dataset Construction.} All 568 problems are curated by experienced hardware engineers covering the standard digital-design curriculum, from logic gates to graduate-level processor architecture. L1/L2 bundles include statements rewritten from HDLBits~\citep{hdlbits} and other public seed materials (used only as prompt-level scaffolding; reference RTL and testbenches are re-authored), while all L3--L5 system-level bundles are authored from scratch against an internal curriculum. Steps~1 through 4 in \autoref{fig:pipeline} trace the pipeline; every bundle is validated by replaying its reference RTL against the testbench (568/568) in \textit{Agent Harbor}, our deployment-style harness. \autoref{fig:benchmark_bundle_stats} shows complexity growing structurally with level in prompt length, interface surface, and artifact size.

\begin{table*}[t]
\centering
\small
\caption{Five curation levels of \benchmark, ordered by hardware design complexity.}
\label{tab:level_overview}
\resizebox{1.0\columnwidth}{!}{%
\begin{tabular}{cll}
\toprule
\rowcolor{LevelHeader}
\textbf{Level} & \textbf{Name} & \textbf{Representative Problems} \\
\midrule
\rowcolor{LevelOne}
\textbf{L1} & Basic Comb. & AND/OR/XOR gates, multiplexers, encoders, adders, and shifters \\
\rowcolor{LevelTwo}
\textbf{L2} & Sequential  & Flip-flops, counters, finite-state machines, shift registers, and sequence detectors \\
\rowcolor{LevelThree}
\textbf{L3} & Module      & ALUs, register files, FIFOs, CRC blocks, SPI controllers, and AXI-Lite peripherals \\
\rowcolor{LevelFour}
\textbf{L4} & System      & RISC-V CPUs, caches, DMA engines, interrupt controllers, and bus arbiters \\
\rowcolor{LevelFive}
\textbf{L5} & Expert      & Dual-core out-of-order SoC, pipelined RISC-V CPU, and minimal SoC integration \\
\bottomrule
\end{tabular}
}
\end{table*}

\begin{figure*}[!tbp]
\centering
\resizebox{0.99\textwidth}{!}{\includegraphics{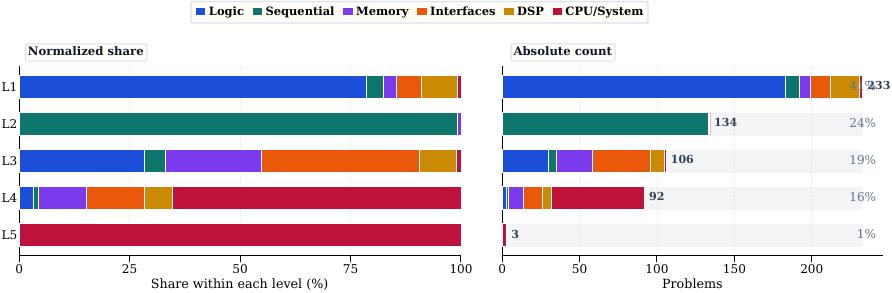}}
\caption{Benchmark composition across levels: normalized domain mix (left) and absolute counts (right). Lower levels emphasize logic and sequential blocks; upper levels add memories, interfaces, DSP blocks, and full CPU/SoC designs.}
\label{fig:benchmark_domain_mix}
\end{figure*}

\textbf{Difficulty Levels and Coverage.} \autoref{tab:level_overview} lists the five curation levels and \autoref{fig:benchmark_domain_mix} gives per-level domain mix and counts. Coding style tracks the hierarchy. L1 uses combinational \texttt{assign}, L2 uses clocked \texttt{always @(posedge clk)} with non-blocking assignments, L3 introduces parameterized modules, and L4 and L5 require multi-module system integration. For quantitative reporting we merge the three-task L5 slice into L4+ while retaining the five-level view for benchmark construction.

\textbf{Comparison with Existing Benchmarks.} \autoref{tab:benchmark_comparison} positions \benchmark relative to prior work. Prior work differs in both evaluation unit and protocol: RTL-Repo contains over 4,000 repository-context completion samples, while RTLLM includes design-quality evaluation. \benchmark contributes 568 task bundles with graded difficulty and artifact-level review, rather than claiming the largest sample count.

\begin{wraptable}[14]{r}{0.55\columnwidth}
\centering
\tiny
\vspace{-12pt}
\caption{Selected prior evaluation resources. Counts refer to the units listed, not a common difficulty scale.}
\label{tab:benchmark_comparison}
\resizebox{\linewidth}{!}{%
\begin{tabular}{lrl}
\toprule
\textbf{Resource} & \textbf{Count} & \textbf{Evaluation unit} \\
\midrule
VerilogEval~\citep{verilogeval} & 156 & HDLBits-based problems \\
RTLLM (original)~\citep{rtllm} & 29 & RTL design tasks \\
RTL-Repo~\citep{rtlrepo} & $>$4,000 & Repository-context samples \\
AutoChip~\citep{autochip} & 120 & HDLBits prompts/testbenches \\
\midrule
\benchmark & 568 & Graded task bundles \\
\bottomrule
\end{tabular}}
\end{wraptable}
\textbf{Problem Format.} Each released task is a three-file public bundle: \texttt{problem.md} contains the task brief seen by the model, \texttt{config.yaml} records interface metadata, and \texttt{testbench.v} is the benchmark-side execution harness. During benchmark construction, maintainers also replay a verified \texttt{reference.v} against each harness to confirm 568/568 reference pass; this validation anchor is excluded from the default public dataset, and the model under evaluation never sees the harness or reference RTL (\autoref{sec:eval_method}). \autoref{fig:problem_format} gives the schema, and \autoref{app:release} summarizes the release package and access links.

\begin{figure*}[!tbp]
\centering
\captionsetup[subfigure]{font=small,labelfont=bf,skip=3pt}
\begin{subfigure}[t]{0.38\textwidth}
\vspace{0pt}
\centering
\begin{lstlisting}[numbers=none,basicstyle=\ttfamily\fontsize{6.4}{7.6}\selectfont,frame=single,xleftmargin=2pt,xrightmargin=2pt]
module edge_detector(
  input  clk, rst, sig_in,
  output rising, falling);
  reg sig_prev;
  always @(posedge clk, posedge rst)
    if (rst) sig_prev <= 1'b0;
    else     sig_prev <= sig_in;
  assign rising  = sig_in & ~sig_prev;
  assign falling = ~sig_in & sig_prev;
endmodule
\end{lstlisting}
\caption{Generated RTL module.}
\end{subfigure}
\hfill
\begin{subfigure}[t]{0.6\textwidth}
\vspace{0pt}
\centering
\includegraphics[width=\linewidth]{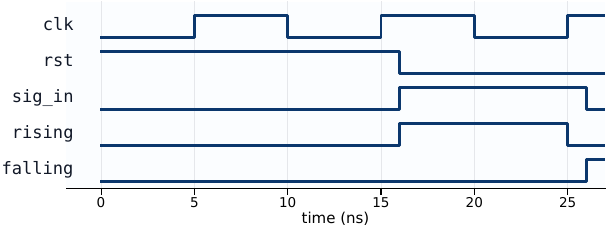}
\caption{Waveform: \texttt{sig\_in} holds high for $\sim$10\,ns and drops only in the last cycle before \texttt{\$finish}, so \texttt{falling} pulses for a single clock while \texttt{rising} is exercised for a full cycle.}
\end{subfigure}
\begin{subfigure}[c]{1.0\textwidth}
\centering
\includegraphics[width=0.95\linewidth]{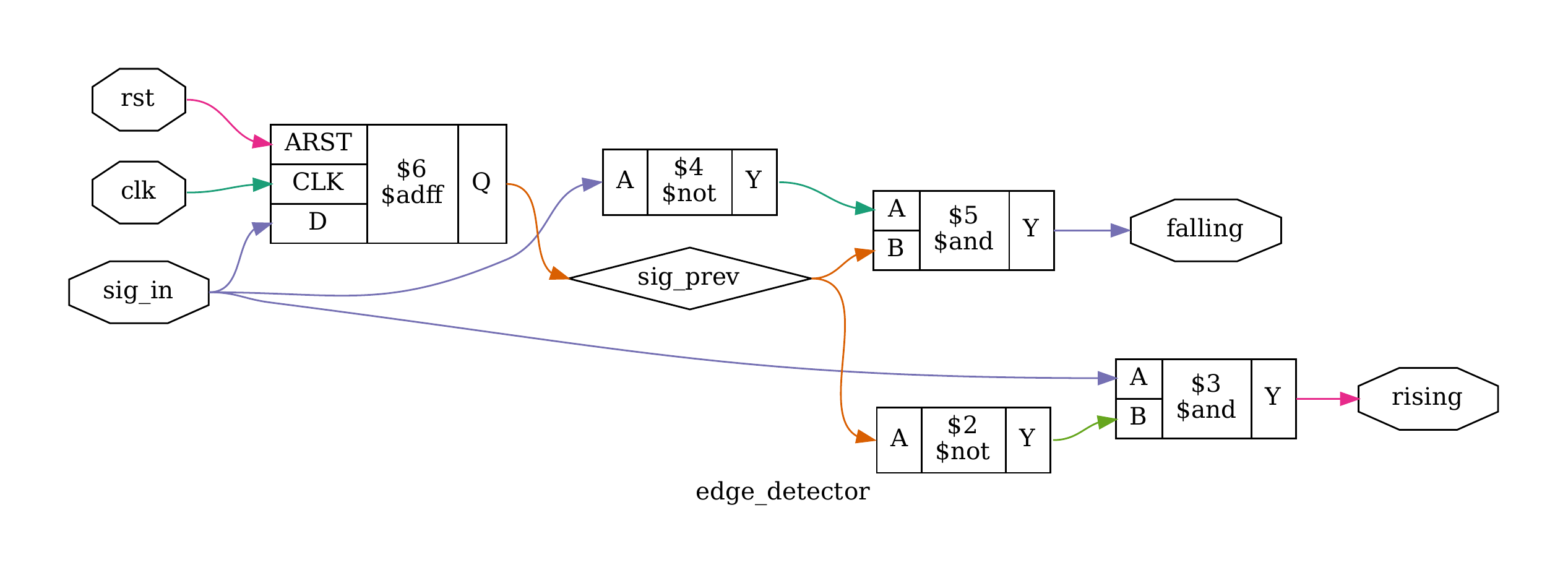}
\caption{Synthesized circuit view. Two symmetric AND-NOT cones fed by the flip-flop \texttt{sig\_prev} produce \texttt{rising} and \texttt{falling}; only the \texttt{rising} cone sees sustained activity under the bundled stimulus, while the \texttt{falling} cone toggles for a single clock.}
\end{subfigure}
\caption{Case study, Problem~229 (Edge Detector, L3). The RTL is correct and passes bundled simulation, but waveform/circuit evidence exposes asymmetric stimulus coverage: \texttt{falling} is exercised only at the simulation boundary. Artifact review flags insufficient verification evidence that execution alone does not expose.}
\label{fig:edge_case}
\end{figure*}

\textbf{Case Study Preview.} \autoref{fig:edge_case} previews Problem~229 (Edge Detector, L3), where the model's RTL is structurally correct yet the bundled testbench exercises one output path for a full clock cycle and the complementary path only at the edge of the simulation window. The artifact-level inspection surfaces this asymmetric stimulus that an execution-only verdict labels as ``PASSED''; we revisit it in \autoref{sec:analysis} as a representative of the broader \emph{coverage-gap} pattern documented quantitatively in \autoref{sec:analysis}.

\section{Artifact-Aware Evaluation Suite}
\label{sec:eval_method}

\textbf{Functional Execution.} In Step~5 of \autoref{fig:pipeline}, agent receives a task brief and submits a single RTL draft. Agent Harbor compiles the draft with Icarus Verilog~\citep{iverilog} against the problem's released testbench, runs it through \texttt{vvp}, and counts passing cases. All benchmark-side harnesses are prevalidated against maintained reference solutions. The execution score is $S_{\mathrm{func}} = 100 \cdot \frac{n_{\mathrm{pass}}}{n_{\mathrm{test}}},
\label{eq:func_score}$ where $n_{\mathrm{pass}}/n_{\mathrm{test}}$ is the pass ratio, with partial credit for partial specification satisfaction.

\textbf{RTL-Level Assessment.} A code-specialized LLM reviews the submitted RTL on the six dimensions $\mathcal{D}_{\mathrm{rtl}}$ in \autoref{tab:judge_dims}, assigning per-dimension scores $s^{\mathrm{rtl}}_d \in [1,10]$ and weights $w^{\mathrm{rtl}}_d$ with $\sum_{d} w^{\mathrm{rtl}}_d = 1$; the RTL-level score is $S_{\mathrm{rtl}} = \sum_{d \in \mathcal{D}_{\mathrm{rtl}}} w^{\mathrm{rtl}}_d s^{\mathrm{rtl}}_d$. This captures first-pass RTL quality beyond executability, covering logical fidelity, synthesizability, and style issues that would usually be corrected before regression, lint, or synthesis. To stabilize judge behavior, deterministic score caps fire on observable execution outcomes. Compilation failure caps correctness and synthesizability at~3, simulation failure caps correctness at~5, inferred latches cap synthesizability at~5, and sequential blocking assignments cap best-practices at~4.

\textbf{Artifact-Level Assessment.} A vision-language LLM evaluates the RTL together with simulation waveform images and Yosys-produced circuit schematics~\citep{yosys}, mirroring how engineers inspect agent-generated designs beyond source alone. Over the four artifact dimensions $\mathcal{D}_{\mathrm{art}}$ in \autoref{tab:judge_dims}, with $s^{\mathrm{art}}_d \in [1,10]$ and weights $w^{\mathrm{art}}_d$ summing to one, the artifact-level score is $S_{\mathrm{art}} = \sum_{d \in \mathcal{D}_{\mathrm{art}}} w^{\mathrm{art}}_d s^{\mathrm{art}}_d$. Analogous caps apply. Compilation failure caps functionality and architecture at~3, and waveform anomalies cap functionality at~5 and waveform analysis at~4.

\textbf{Final Score.} Per-dimension judge scores live in $[1, 10]$, so each weighted-mean overall judge score $S_{\mathrm{rtl}}, S_{\mathrm{art}} \in [1, 10]$. The combined quality component is $S_{\mathrm{qual}} = 5\,(S_{\mathrm{rtl}} + S_{\mathrm{art}}) \in [10, 100]$ (sum of two judge scores in $[2, 20]$, rescaled by $\times 5$); the lower bound of 10 follows directly from the per-dimension floor of 1. The combined benchmark score is $S_{\mathrm{comb}} = 0.6\,S_{\mathrm{func}} + 0.4\,S_{\mathrm{qual}}$. The 60/40 split prioritizes functional correctness while still surfacing RTL quality, but rankings are stable under any 100/0 to 0/100 split (Spearman ${\geq}\,0.987$, top-5 preserved); we therefore treat $S_{\mathrm{comb}}$ as a presentational convenience and report $S_{\mathrm{func}}$ and the conditional-quality diagnostic separately in all primary analyses. Because the RTL-level correctness dimension partially overlaps with functional execution, the effective weight on behavioral correctness is about 75\%.

\begin{table*}[t]
\centering
\footnotesize
\caption{Judge dimensions and evidence used in RTL-level and artifact-level assessment.}
\label{tab:judge_dims}
\resizebox{1.0\textwidth}{!}{%
\begin{tabular}{@{}lrl@{\hspace{6pt}}lrl@{}}
\toprule
\multicolumn{3}{>{\columncolor{JudgeRTL}}c}{\textbf{RTL-Level Assessment}} & \multicolumn{3}{>{\columncolor{JudgeArtifact}}c}{\textbf{Artifact-Level Assessment}} \\
\cmidrule(lr){1-3} \cmidrule(lr){4-6}
\rowcolor{JudgeHeader}
\textbf{Dimension} & \textbf{Weight} & \textbf{Focus} & \textbf{Dimension} & \textbf{Weight} & \textbf{Focus} \\
\midrule
\cellcolor{JudgeRTL}Correctness        & 35\% & Logic matches specification & \cellcolor{JudgeArtifact}Functionality     & 40\% & Meets all requirements \\
\cellcolor{JudgeRTL}Synthesizability   & 20\% & Clean, synthesizable RTL   & \cellcolor{JudgeArtifact}Architecture      & 30\% & Design structure quality \\
\cellcolor{JudgeRTL}Best Practices     & 20\% & Proper HDL coding style    & \cellcolor{JudgeArtifact}Waveform Analysis & 20\% & Timing correctness \\
\cellcolor{JudgeRTL}Code Quality       & 15\% & Structure and modularity   & \cellcolor{JudgeArtifact}Circuit Structure & 10\% & Structural soundness \\
\cellcolor{JudgeRTL}Efficiency         & 5\%  & Resource utilization       & \cellcolor{JudgeArtifact}Evidence          & --   & Waveforms and schematics \\
\cellcolor{JudgeRTL}Readability        & 5\%  & Naming and formatting      & \cellcolor{JudgeArtifact}Execution Context & --   & Compile/sim status \\
\bottomrule
\end{tabular}
}
\end{table*}

\section{Experiments}
\textbf{Models.}\label{sec:model_training}\ We evaluate 26 public models from nine organizations plus two open-weight 32B calibration baselines (\autoref{tab:models}). Verilog-32B-Instruct and Verilog-32B-Thinking are calibration baselines, not separate contributions; headline ranking claims refer to the 26 public models. Both are 32B variants of the open-weight IQuest-Coder-V1-40B base~\citep{iquest_coder_v1}, use public/open-source and open-model-generated Verilog data, are MinHash-deduplicated against the benchmark test set, and serve only as calibration points. The paper aliases Verilog-32B-Instruct and Verilog-32B-Thinking correspond to the public IndustrialCoder and IndustrialCoder-Thinking releases, respectively, under Apache~2.0; direct links and reproduction scope appear in \autoref{app:release}. \textbf{Task Input.} Each run reads \texttt{problem.md} (functional description, module interface, optional I/O examples); models see no testbench, reference RTL, or prior-attempt feedback. \textbf{Decoding.} Greedy (temperature=0), one sample per problem, 32{,}768-token output budget; no repair, self-consistency, retrieval, or tool calls. Output truncation is rare for capable models ($<2\%$ for Claude/GLM-5/GPT-5.2/GPT-OSS-120B) but explains part of the bottom-tier collapse (Qwen3.5-0.8B hits the budget on 57\% of problems; per-model rates in \autoref{app:prompts}). \textbf{Judging.} The default judge is Kimi-K2.5~\citep{kimi_k25} (temperature~0, \texttt{max\_tokens}=32{,}768) over \texttt{problem.md}, the RTL, and the paired waveform + Yosys schematic; per-dimension scores combine via \autoref{sec:eval_method}. Because this judge shares lineage with one evaluated family, we additionally run the full 26-model subset with open-weight Qwen3-VL-235B-A22B-Instruct~\citep{qwen3_vl} and Gemma-3-27B-IT~\citep{gemma3}, cross-referenced against a 320-artifact three-expert re-annotation (\autoref{sec:analysis}). Functional testing is judge-independent.

\begin{figure*}[t]
\centering
\begin{minipage}[t]{0.49\textwidth}
\centering
\footnotesize
\setlength{\abovecaptionskip}{2pt}
\setlength{\belowcaptionskip}{0pt}
\captionof{table}{95\% bootstrap CIs (10{,}000 resamples over problem IDs) on combined score for the \emph{full-benchmark} top-5 public models. Intervals are descriptive; L3--L4+ top-5 differs (see text).}
\label{tab:bootstrap_ci}
\begin{tabular}{@{}lcc@{}}
\toprule
\textbf{Model} & \textbf{Comb.} & \textbf{95\% CI} \\
\midrule
Claude Sonnet 4.6    & 84.5 & [82.9, 86.1] \\
GLM-5                & 84.1 & [82.3, 85.9] \\
GPT-5.2              & 83.7 & [81.9, 85.5] \\
Gemini 3 Pro Preview & 82.0 & [79.8, 84.1] \\
GLM-4.7              & 81.3 & [79.1, 83.3] \\
\bottomrule
\end{tabular}
\end{minipage}\hfill
\begin{minipage}[t]{0.49\textwidth}
\centering
\vspace{0pt}
\includegraphics[width=0.76\linewidth]{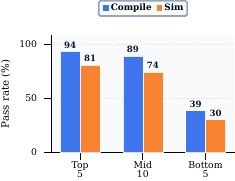}
\setlength{\abovecaptionskip}{2pt}
\setlength{\belowcaptionskip}{0pt}
\caption{Execution pass rates by model tier.}
\label{fig:compile_sim_gap}
\end{minipage}
\vspace{-6pt}
\end{figure*}

\begin{table*}[t]
\centering
\tiny
\caption{Results on \benchmark. Rows group closed-frontier systems, public models, and open-weight calibration baselines; \faLock\ = undisclosed parameter count. MoE sizes shown as \textit{total}A\textit{active} (e.g., 480BA35B). Comp./Sim.\ are pass rates; Functional/Quality/Combined are 0--100 scores.}
\label{tab:main_results}
\resizebox{1.0\textwidth}{!}{%
\begin{tabular}{lrccccccc}
\toprule
\textbf{Model} & \textbf{Size} & \textbf{Comp.} & \textbf{Sim.} & \textbf{Func.} & \textbf{Code J.} & \textbf{LLM J.} & \textbf{Qual.} & \textbf{Comb.} \\
\midrule
\rowcolor{TopColor}
Claude Sonnet 4.6           & \faLock                  & 96.1 & 83.6 & 91.9 & 75.4 & 71.7 & 73.5 & \textbf{84.5} \\
\rowcolor{TopColor}
GPT-5.2                     & \faLock                  & 94.9 & 81.2 & 89.6 & 77.5 & 72.4 & 74.9 & 83.7 \\
\rowcolor{TopColor}
Gemini 3 Pro Preview        & \faLock                  & 90.0 & 79.8 & 87.2 & 76.9 & 71.8 & 74.3 & 82.0 \\
\rowcolor{MidColor}
Kimi-K2.5                   & 1000B${\mathrm{A}}$32B & 86.4 & 80.3 & 84.4 & 70.8 & 68.4 & 69.6 & 78.5 \\
\rowcolor{MidColor}
Kimi-K2-Instruct            & 1000B${\mathrm{A}}$32B & 93.3 & 74.7 & 84.3 & 72.5 & 66.7 & 69.5 & 78.4 \\
\rowcolor{MidColor}
Kimi-K2-Thinking            & 1000B${\mathrm{A}}$32B & 82.9 & 75.0 & 80.1 & 68.5 & 64.6 & 66.6 & 74.7 \\
\rowcolor{MidColor}
GLM-5                       & 744B${\mathrm{A}}$40B  & 94.5 & 81.7 & 90.3 & 77.7 & 72.3 & 74.9 & \textbf{84.1} \\
\rowcolor{MidColor}
DeepSeek-V3.1-Terminus      & 685B${\mathrm{A}}$37B  & 90.7 & 72.2 & 82.1 & 72.1 & 65.5 & 68.8 & 76.8 \\
\rowcolor{MidColor}
DeepSeek-V3.2               & 685B${\mathrm{A}}$37B  & 87.0 & 71.0 & 79.7 & 70.3 & 64.5 & 67.3 & 74.7 \\
\rowcolor{MidColor}
Qwen3-Coder-480B-A35B-Instruct & 480B${\mathrm{A}}$35B  & 92.1 & 76.9 & 85.0 & 72.2 & 65.6 & 68.9 & \textbf{78.6} \\
\rowcolor{MidColor}
Qwen3.5-397B-A17B          & 397B${\mathrm{A}}$17B  & 65.5 & 59.0 & 62.9 & 65.0 & 57.9 & 61.4 & 62.3 \\
\rowcolor{MidColor}
MiniMax-M2.1                & 240B                    & 83.6 & 67.2 & 75.5 & 65.1 & 60.4 & 62.7 & 70.4 \\
\rowcolor{MidColor}
MiniMax-M2.5                & 230B${\mathrm{A}}$10B  & 88.9 & 70.2 & 79.9 & 70.0 & 63.7 & 66.8 & 74.7 \\
\rowcolor{MidColor}
GLM-4.7                     & 179B                    & 92.1 & 78.0 & 86.9 & 75.6 & 70.1 & 72.8 & 81.3 \\
\rowcolor{MidColor}
GPT-OSS-120B                & 120B                    & 91.9 & 78.0 & 86.0 & 75.5 & 69.2 & 72.2 & \textbf{80.5} \\
\rowcolor{MidColor}
Qwen3-Coder-Next            & 80B${\mathrm{A}}$3B    & 82.0 & 63.9 & 72.8 & 65.1 & 58.9 & 62.0 & 68.5 \\
\rowcolor{MidColor}
Qwen3-Next-80B-A3B-Instruct & 80B${\mathrm{A}}$3B    & 88.0 & 65.5 & 76.5 & 66.9 & 59.9 & 63.4 & 71.2 \\
\rowcolor{MidColor}
Qwen3-Next-80B-A3B-Thinking & 80B${\mathrm{A}}$3B    & 80.4 & 66.5 & 73.4 & 66.6 & 61.6 & 64.0 & 69.6 \\
\rowcolor{MidColor}
Seed-OSS-36B                & 36B                     & 82.9 & 64.8 & 72.9 & 66.9 & 60.7 & 63.8 & 69.3 \\
\rowcolor{MidColor}
Qwen3-Coder-30B-A3B-Instruct & 30B${\mathrm{A}}$3B    & 81.0 & 60.2 & 69.6 & 62.3 & 54.5 & 58.3 & 65.1 \\
\rowcolor{MidColor}
Qwen3.5-27B                 & 27B                     & 70.2 & 63.6 & 67.3 & 64.1 & 59.1 & 61.6 & 65.0 \\
\rowcolor{MidColor}
GPT-OSS-20B                 & 20B                     & 85.2 & 72.2 & 79.4 & 70.9 & 63.9 & 67.0 & 74.4 \\
\rowcolor{MidColor}
Qwen3.5-9B                  & 9B                      & 44.9 & 40.9 & 42.7 & 47.8 & 43.7 & 45.7 & 43.9 \\
\rowcolor{MidColor}
Qwen3.5-4B                  & 4B                      & 45.6 & 35.0 & 38.7 & 44.7 & 39.7 & 42.2 & 40.1 \\
\rowcolor{MidColor}
Qwen3.5-2B                  & 2B                      & 33.8 & 16.4 & 21.2 & 30.9 & 25.3 & 28.1 & 23.9 \\
\rowcolor{MidColor}
Qwen3.5-0.8B                & 0.8B                    &  3.7 &  1.1 &  1.4 & 15.4 & 13.1 & 14.3 &  6.5 \\
\midrule
\rowcolor{LowColor}
Verilog-32B-Instruct        & 32B                     & 93.7 & 73.4 & 83.0 & 70.7 & 64.4 & 67.4 & 76.8 \\
\rowcolor{LowColor}
Verilog-32B-Thinking        & 32B                     & 89.3 & 68.7 & 78.8 & 68.5 & 62.1 & 65.2 & 73.4 \\
\bottomrule
\end{tabular}
}
\end{table*}

\begin{figure*}[t]
\centering
\includegraphics[width=1.0\textwidth]{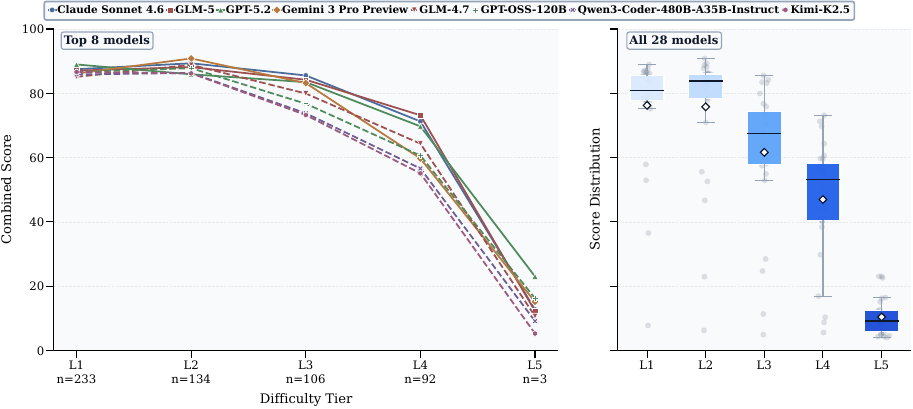}
\caption{Combined scores by tier for the top~8 models, with score distributions across all 28 at each tier. L4 and L5 are shown separately here; primary robustness analyses merge them as L4+.}
\label{fig:difficulty_curve}
\end{figure*}

\begin{figure*}[!tbp]
\centering
\resizebox{1.0\textwidth}{!}{%
\includegraphics[width=\textwidth]{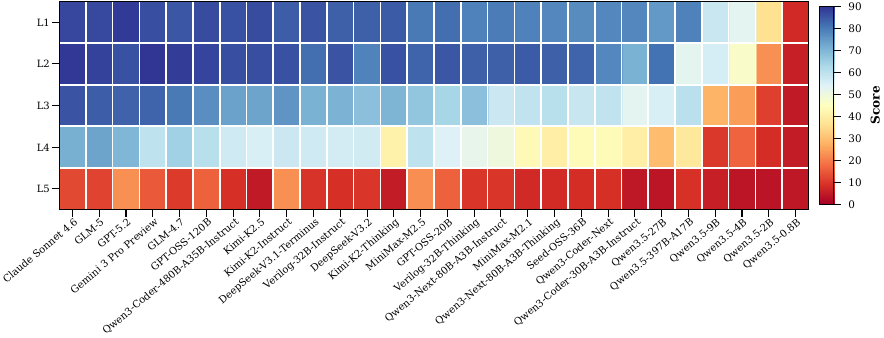}
}
\caption{Per-model combined scores (0--100) across all five tiers for 28 models, with columns sorted by overall score. L5 has only three tasks and is shown separately for completeness; primary robustness analyses merge it into L4+.}
\label{fig:level_heatmap}
\end{figure*}

\textbf{Results.} \autoref{tab:main_results} reports the full 568-problem ranking (26~public models plus two calibration-only 32B baselines; Qwen3-Next-80B-A3B-Thinking is scored on 567 after one timeout). Because 367~L1/L2 problems are textbook-style and L5 has only three tasks, we treat the 201-problem L3 to L4+ aggregate (with L4+ merging 92 L4 system tasks and 3 L5 stress tests into a 95-task top-end slice) as the primary robustness view.
\textbf{Overall Ranking.} We report two complementary top-5 views. The \emph{full-benchmark} top-5 (Table~\ref{tab:bootstrap_ci}) is Claude Sonnet~4.6 (84.5), GLM-5 (84.1), GPT-5.2 (83.7), Gemini~3~Pro~Preview (82.0), and GLM-4.7 (81.3), with the leading three clustered near~84 and small gaps relative to bootstrap uncertainty. The \emph{L3--L4+} top-5 is GLM-5 (78.1), Claude Sonnet~4.6 (77.9), GPT-5.2 (76.3), GLM-4.7 (71.8), and Gemini~3~Pro~Preview (71.4); relative to the full-benchmark view, harder tiers change the ordering inside the top group. An equal-weight L1 through L4+ macro-average preserves this top-5 at Spearman~0.993.
\textbf{Execution and Quality Gaps.} \autoref{fig:compile_sim_gap} shows that compilation pass rates remain above simulation pass rates across tiers (94/81 for top-5, 89/74 for mid-10, and 39/30 for bottom-5), while top-10 code-quality scores still lag functional scores (69 to 75 vs.\ 82 to 92). Working code therefore remains short of strong RTL style.
\textbf{Difficulty Cliff.} \autoref{fig:difficulty_curve} shows top models holding the 85 to 91 band through L1 and L2, declining at L3 (73 to 86), and dropping sharply at L4+ (54 to 71). In this benchmark, the largest drop occurs between module-level and system-level design, with the top-8 spread widening from 4 points at L1 to nearly 18 at L4+. \autoref{fig:level_heatmap} shows the same cliff column-wide across all 28 models (full numbers in \autoref{tab:full_level_breakdown}). A few models score higher on L2 than L1, likely because sequential templates such as \texttt{always @(posedge clk)} are well represented in training data.
\textbf{Small Models.} Smaller models stay below the useful threshold. Qwen3.5-0.8B compiles only 3.7\% of problems with functional score~1.4.
\section{Analysis}
\label{sec:analysis}

\begin{wrapfigure}[22]{r}{0.54\columnwidth}
\vspace{-10pt}
\centering
\includegraphics[width=1.0\linewidth]{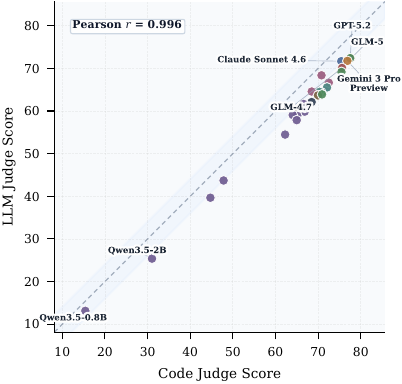}
\caption{Code Judge vs.\ LLM Judge scores across all 28 models. Pearson $r > 0.99$.}
\label{fig:judge_comparison}
\end{wrapfigure}
\textbf{Code Quality.} \autoref{fig:judge_comparison} compares the two judge scores: the Code Judge is more lenient than the LLM Judge (avg.\ gap 5.4~pts) but the two correlate strongly at model ($r > 0.99$) and problem level ($r = 0.93$, 15{,}771 pairs). Among 10{,}280 sim-passing cases, 1{,}187 (11.6\%) still receive an artifact score $\geq 2$ below code-judge, with mean waveform-analysis score 2.9 vs.\ 7.3 overall---visual inspection surfaces timing/structural mismatches code-only review misses.

\textbf{Judge Validation.} Because Kimi-K2.5 belongs to an evaluated family, we check expert agreement and three-judge stability. We sample 80 problems across five levels $\times$ four representative models (Claude Sonnet 4.6, GPT-5.2, Qwen3-Coder-480B-A35B-Instruct, Qwen3.5-27B); three hardware engineers score the resulting 320 artifacts with the same rubric. Krippendorff's $\alpha_{\text{ordinal}} = 0.92$; Kimi-K2.5 tracks expert consensus at $\rho = 0.84$. Re-running the benchmark with two additional VLM judges---Qwen3-VL-235B-A22B-Instruct~\citep{qwen3_vl} (Alibaba) and Gemma-3-27B-IT~\citep{gemma3} (Google)---yields L3--L4+ artifact-mean Spearman $\rho_{\text{Kimi,Qwen}}{=}0.92$, $\rho_{\text{Kimi,Gemma}}{=}0.73$, $\rho_{\text{Qwen,Gemma}}{=}0.60$ (n=26). The first two correlations are strong and the Qwen--Gemma comparison is moderate, so we use them as evidence for top-tier robustness rather than exact rank agreement. The common-set bootstrap analysis for the default Kimi judge uses 290 problems (\autoref{tab:common_set_qc}); it is distinct from the per-judge available-response analysis and is not a 290/272-problem matched comparison. Gemma does \emph{not} favor Gemini-3 Pro Preview (Gemma ranks Gemini \#4 vs.\ Kimi's \#3). For the selected models in \autoref{tab:cross_judge_family}, L3--L4+ \textsc{qual}$_{\text{cond}}$ agrees within $\leq 0.5$ on a 10-pt scale. Per-judge valid-score sim-passing denominators differ (Kimi $n{=}2155$, Gemma $n{=}2177$, Qwen $n{=}958$). The cross-judge loader excludes errors, missing/zero scores, and scores outside [1,10]; the original diagnostic-mass analysis below excludes errors and missing/zero scores and reports $n{=}2206$. These aggregates use different filters and are not paired estimates; endpoint dropouts further limit comparison.

\begin{table*}[!tb]
\centering
\scriptsize
\caption{L3--L4+ \textsc{qual}$_{\text{cond}}$ (mean artifact score on sim-passing submissions, 1--10 scale) for selected top/family models under three VLM judges. Range = max~$-$~min across judges; this subset illustrates the scale of cross-judge variation and is not a formal all-model rank test.}
\label{tab:cross_judge_family}
\resizebox{0.98\textwidth}{!}{%
\begin{tabular}{lcccc}
\toprule
\textbf{Model} & \textbf{Kimi-K2.5 (Moonshot)} & \textbf{Qwen3-VL (Alibaba)} & \textbf{Gemma-3-27B (Google)} & \textbf{Range} \\
\midrule
Kimi-K2.5            & 7.38 & 7.53 & 7.40 & 0.15 \\
Kimi-K2-Instruct     & 7.08 & 7.53 & 7.31 & 0.45 \\
Kimi-K2-Thinking     & 7.08 & 7.09 & 7.58 & 0.50 \\
Claude Sonnet~4.6    & 7.26 & 7.35 & 7.45 & 0.19 \\
GLM-5                & 7.42 & 7.62 & 7.41 & 0.21 \\
GPT-5.2              & 7.56 & 7.76 & 7.48 & 0.28 \\
\bottomrule
\end{tabular}
}
\end{table*}

\begin{table*}[!tb]
\centering
\scriptsize
\setlength{\abovecaptionskip}{2pt}
\setlength{\belowcaptionskip}{3pt}
\caption{Artifact-quality robustness checks: stable high-quality cluster; uncertain within-cluster ranks.}
\label{tab:judge_validation}
\begingroup
\setlength{\tabcolsep}{4pt}
\renewcommand{\arraystretch}{0.90}
\begin{tabularx}{\textwidth}{@{}>{\raggedright\arraybackslash\bfseries}p{0.17\textwidth}>{\raggedright\arraybackslash}X>{\raggedright\arraybackslash\bfseries}p{0.21\textwidth}@{}}
\toprule
\rowcolor{RobustHeader}
\textbf{Check} & \textbf{Key evidence} & \textbf{Conclusion} \\
\midrule
\cellcolor{RobustCheck}Human re-annotation
& 3 experts / 320 artifacts; $\alpha_{\text{ordinal}}{=}0.92$; expert--Kimi $\rho{=}0.84$
& \cellcolor{RobustTakeaway}\textcolor{RobustTakeText}{Reproducible rubric} \\
\cellcolor{RobustCheck}Judge triangulation
& Kimi/Qwen/Gemma: $\rho{=}0.92/0.73/0.60$; Kimi/Gemma top-10 identical
& \cellcolor{RobustTakeaway}\textcolor{RobustTakeText}{Stable top group} \\
\cellcolor{RobustCheck}Score ablation
& Top-5 Spearman vs.\ default: code-only 0.995; artifact-only 0.998
& \cellcolor{RobustTakeaway}\textcolor{RobustTakeText}{Not score-stream fragile} \\
\cellcolor{RobustCheck}Backend checks
& 5{,}299 sim-pass; synth 95.1/100.0\%; lint 61.4/89.8\%; Fisher $p{<}10^{-11}$
& \cellcolor{RobustTakeaway}\textcolor{RobustTakeText}{Tracks backend hygiene} \\
\bottomrule
\end{tabularx}
\endgroup
\end{table*}

\begin{wraptable}[14]{r}{0.34\columnwidth}
\centering
\vspace{-10pt}
\footnotesize
\caption{Spearman $\rho$ vs.\ the default 60/40 functional/quality split across alternative weightings, over all 26 public models.}
\label{tab:weight_sensitivity}
\begin{tabular}{@{}lcc@{}}
\toprule
\textbf{Weight} & \textbf{$\rho$} & \textbf{Top-5} \\
\midrule
100/0 (func only) & 0.998 & same \\
80/20             & 0.998 & same \\
70/30             & 0.998 & same \\
60/40 (default)   & 1.000 & same \\
50/50             & 0.998 & same \\
40/60             & 0.997 & same \\
0/100 (qual only) & 0.987 & same \\
\bottomrule
\end{tabular}
\end{wraptable}
\textbf{Ranking Robustness.} Recomputing combined scores with code-only or artifact-only quality preserves the top-5 at Spearman~0.995/0.998 vs.\ default; \autoref{tab:weight_sensitivity} extends this to seven splits from 100/0 to 0/100, with $\rho \geq 0.987$ and unchanged top-5 in every case. Removing the per-dimension caps of \autoref{sec:eval_method} also leaves the combined leaderboard unchanged ($\rho = 1.000$, top-5 stable) and the L4+ \textsc{qual}$_{\text{cond}}$ ranking near-invariant ($\rho = 0.996$, one adjacent swap inside top-15). The $<6$ threshold is an empirical screening cutoff, not a correctness guarantee implied by the per-dimension caps. For example, functionality $\leq5$ and waveform $\leq4$ still permit an aggregate of 6.8 when the other dimensions score 10. We therefore report threshold sensitivity (\autoref{fig:threshold_sweep}) rather than treating 6 as a structural boundary. Across 5{,}299 sim-passing artifacts, backend checks are consistent with the artifact-quality trend: low-quality artifacts (artifact $\leq 5$, gap $\geq 2$) are less likely than high-quality artifacts (artifact $\geq 8.5$, gap $<1$) to pass Yosys synthesis (95.1\% vs.\ 100.0\%) and Verilator lint-clean (61.4\% vs.\ 89.8\%; 28.4-pp gap), Fisher-exact $p<10^{-11}$, monotone across intermediate thresholds. We treat these as backend-correlated checks because the artifact judge also sees Yosys schematics.

\begin{figure}[t]
\centering
\includegraphics[width=0.62\linewidth]{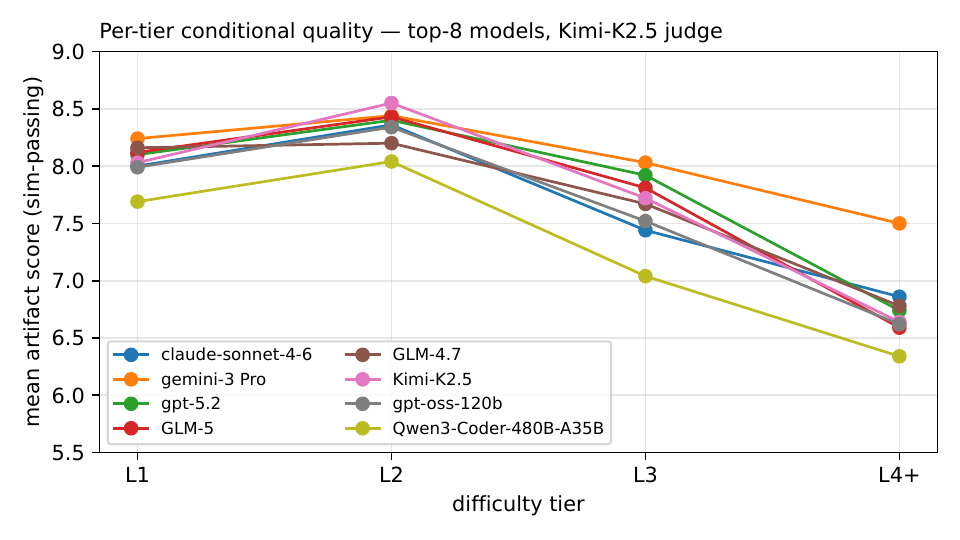}
\caption{Per-tier \textsc{qual}$_{\text{cond}}$, top-8 public models. Gemini~3~Pro holds L4+ rank~1.}
\label{fig:per_tier_qc}
\end{figure}
\textbf{Conditional Quality Ranking.} The leaderboard-level robustness above is a property of the execution-dominated 60/40 score; it is not a claim that the artifact judge is rank-discriminative on top of execution. Diagnostic value surfaces when the artifact judge is \emph{conditioned} on simulation success: among 2{,}206 L3--L4+ sim-passing submissions, \textbf{29.6\%~(653)} receive an artifact score below~6 under the default Kimi-K2.5 judge (22.8\% / 25.8\% under Gemma / Qwen at calibrated thresholds), flagging one in three complex submissions as needing additional verification evidence. Ranking by mean artifact score restricted to sim-passing submissions (\textsc{qual}$_{\text{cond}}$, full table in \autoref{tab:qual_cond}) reorders the high-performing group (Spearman $\rho(\textsc{func}, \textsc{qual}_{\text{cond}}) = 0.37$ full, $0.67$ on L3--L4+; Gemini~3~Pro Preview rises from rank~4 to~2; \autoref{fig:per_tier_qc} visualizes the per-tier cliff). On a sample-bias-controlled common 290-problem set where the top-10 functional models all pass simulation, bootstrap 95\% rank CIs overlap for the top-9 positions while Qwen3-Coder-480B-A35B-Instruct remains below that cluster; we therefore interpret \textsc{qual}$_{\text{cond}}$ as identifying a broad high-quality cluster, not as resolving within-cluster order.

\textbf{Disagreement Subset Taxonomy.} On a stratified sample of \textbf{100} L3--L4+ disagreement cases (50 per tier; artifact $\geq 2$ below code-judge, sim-passing), we replayed each artifact against its bundled \texttt{reference.v}: \textbf{70\% testbench coverage gaps} (the Edge Detector pattern at scale; \textbf{84\%} at L4+), \textbf{12\% real RTL defects}, and \textbf{18\% judge hallucinations} (Wilson 95\% intervals: 60.4--78.1\%, 7.0--19.8\%, and 11.7--26.7\%, respectively). Coverage gaps mean the simulation pass is insufficient evidence rather than proof that the RTL is wrong; real RTL defects are model failures; hallucinations are false positives. The artifact judge is therefore best read as a review-targeting signal that execution-only evaluation lacks, with an 18\% hallucination share among these selected disagreements; this is not a population false-positive rate.

\begin{table}[t]
\centering
\caption{Execution outcomes from the released per-model pass rates, weighted by evaluated task count. Groups are ranks 1--5, 6--15, and the bottom five of all 28 models by combined score; rounding may affect totals.}
\label{tab:error_analysis}
\resizebox{0.70\linewidth}{!}{%
\begin{tabular}{lccc}
\toprule
\textbf{Error Stage} & \textbf{Top-5} & \textbf{Mid-10} & \textbf{Bot-5} \\
\midrule
Compilation failure & 6.5\% & 10.8\% & 61.3\% \\
Compiled, not full pass & 12.7\% & 14.8\% & 8.2\% \\
Full simulation pass & 80.8\% & 74.4\% & 30.5\% \\
\bottomrule
\end{tabular}
}
\end{table}
\textbf{Error Analysis.} \autoref{tab:error_analysis} separates compilation failures, compiled outputs without a full simulation pass, and full passes. For the top five, 6.5\% fail compilation and 12.7\% compile without a full pass. This partition uses the same released pass rates as the main table and does not infer a partial/full-failure split from aggregate data.

\begin{table}[t]
\centering
\small
\caption{Scaling behavior in Qwen3.5.}
\label{tab:scaling}
\resizebox{0.60\linewidth}{!}{%
\begin{tabular}{@{}lrrrr@{}}
\toprule
\textbf{Model} & \textbf{Compile\%} & \textbf{Func.} & \textbf{Combined} \\
\midrule
Qwen3.5-0.8B &  3.7 &  1.4 &  6.5 \\
Qwen3.5-2B & 33.8 & 21.2 & 23.9 \\
Qwen3.5-4B & 45.6 & 38.7 & 40.1 \\
Qwen3.5-9B & 44.9 & 42.7 & 43.9 \\
Qwen3.5-27B & 70.2 & 67.3 & 65.0 \\
Qwen3.5-397B-A17B & 65.5 & 62.9 & 62.3 \\
\bottomrule
\end{tabular}
}
\end{table}
\textbf{Instruct vs.\ Thinking.} Under one-shot greedy decoding, Instruct beats Thinking on all three matched pairs (Kimi-K2 78.4/74.7, Verilog-32B 76.8/73.4, Qwen3-Next-80B-A3B 71.2/69.6); chain-of-thought is likely more beneficial under multi-sample or tool-use protocols.

\textbf{Model Scaling.} The Qwen3.5 series (\autoref{tab:scaling}) shows a capability threshold near~2B and a non-linear 9B-to-27B jump; MoE 397B-A17B trails the 27B dense model by 2.7 points, cautioning against reading total parameters as a proxy for artifact readiness.

\section{Related Work}

\textbf{Code Generation Benchmarks.} HumanEval~\citep{humaneval}, MBPP~\citep{mbpp}, BigCodeBench~\citep{bigcodebench}, and SWE-bench~\citep{swebench} have driven LLM code-gen evaluation, but focus on software (primarily Python) and do not address HDL-specific challenges. Recent evaluations broaden this space to multilingual debugging, repository-level reflection, diagram-grounded programming, and visual game development~\citep{liu2026mdeval,zhang2025turning,chai2026diagrams,zhang2026vgamegym}.

\textbf{Verilog and HDL Benchmarks.} VerilogEval~\citep{verilogeval} (156~problems, pass/fail), RTLLM~\citep{rtllm} (29~original RTL designs), VGen~\citep{vgen}, VeriGen~\citep{verigen}, HDLBits~\citep{hdlbits}, RTL-Repo~\citep{rtlrepo}, AutoChip~\citep{autochip}, and OriGen~\citep{origen} cover HDL generation and project-level RTL tasks under varied evaluation protocols. VeriScope focuses on verification readiness by combining execution with RTL-level and artifact-level review. Recent foundation models also target repository-scale and industrial code intelligence, including hardware-oriented scenarios~\citep{iquest_coder_v1,yang2026incoder}.

\textbf{LLM-as-Judge.} LLM-as-judge methods evaluate generated responses using model-based assessments, with studies of judge reliability and evaluation biases~\citep{mtbench,alpacaeval}. We extend the paradigm to hardware code with domain-specific criteria (synthesizability, HDL coding practices) and multi-modal analysis of simulation artifacts. Adjacent agentic evaluations study executable terminal trajectories, robust function calling, multi-agent diagnosis, and execution-verified data reasoning~\citep{wu2026terminaltraj,zhang2025adc,zhang2024mabc,yang2025agrosql}; our focus is verification-ready HDL artifacts.

\textbf{LLMs for Hardware Design.} ChipNeMo~\citep{chipnemo} and RTLCoder~\citep{rtlcoder} adapt or fine-tune LLMs for chip-design workflows; \benchmark complements them with an evaluation protocol combining execution, RTL review, waveform evidence, and schematic evidence.

\section{Conclusion}

We release \benchmark, a 568-problem hierarchical Verilog benchmark with artifact-aware evaluation. The 60/40 leaderboard is execution-dominated; after simulation passes, the artifact judge flags 29.6\% of L3--L4+ submissions as needing additional verification evidence, shifting evaluation from runnability alone to review-targeted RTL evidence.

\section*{Acknowledgments} This work was supported by the National Natural Science Foundation of China (62525601), the Fundamental Research Funds for the Central University (Grant No.GW2025-19) and supported by State Key Laboratory of Complex \& Critical Software Environment(Grant No. SKLCCSE-2025ZX-26). \bibliography{custom}

@article{bigcodebench,
  title={Bigcodebench: Benchmarking code generation with diverse function calls and complex instructions},
  author={Zhuo, Terry Yue and Vu, Minh Chien and Chim, Jenny and Hu, Han and Yu, Wenhao and Widyasari, Ratnadira and Yusuf, Imam Nur Bani and Zhan, Haolan and He, Junda and Paul, Indraneil and others},
  journal={arXiv preprint arXiv:2406.15877},
  year={2024}
}

@article{qwen25coder,
  title={Qwen2.5-coder technical report},
  author={Hui, Binyuan and Yang, Jian and Cui, Zeyu and Yang, Jiaxi and Liu, Dayiheng and Zhang, Lei and Liu, Tianyu and Zhang, Jiajun and Yu, Bowen and Lu, Keming and others},
  journal={arXiv preprint arXiv:2409.12186},
  year={2024}
}

@article{deepseek_coder,
  title={DeepSeek-Coder: when the large language model meets programming--the rise of code intelligence},
  author={Guo, Daya and Zhu, Qihao and Yang, Dejian and Xie, Zhenda and Dong, Kai and Zhang, Wentao and Chen, Guanting and Bi, Xiao and Wu, Y. and Li, Y. K. and others},
  journal={arXiv preprint arXiv:2401.14196},
  year={2024}
}

@article{mbpp,
  title={Program synthesis with large language models},
  author={Austin, Jacob and Odena, Augustus and Nye, Maxwell and Bosma, Maarten and Michalewski, Henryk and Dohan, David and Jiang, Ellen and Cai, Carrie and Terry, Michael and Le, Quoc and others},
  journal={arXiv preprint arXiv:2108.07732},
  year={2021}
}

@article{humaneval,
  title={Evaluating large language models trained on code},
  author={Chen, Mark and Tworek, Jerry and Jun, Heewoo and Yuan, Qiming and Pinto, Henrique Ponde De Oliveira and Kaplan, Jared and Edwards, Harri and Burda, Yuri and Joseph, Nicholas and Brockman, Greg and others},
  journal={arXiv preprint arXiv:2107.03374},
  year={2021}
}

@article{kimi_k2,
  title={Kimi k2: Open agentic intelligence},
  author={{Kimi Team} and Bai, Yifan and Bao, Yiping and Charles, Y and Chen, Cheng and Chen, Guanduo and Chen, Haiting and Chen, Huarong and Chen, Jiahao and Chen, Ningxin and others},
  journal={arXiv preprint arXiv:2507.20534},
  year={2025}
}

@inproceedings{verilogeval,
  title={{VerilogEval}: Evaluating Large Language Models for Verilog Code Generation}, doi={10.1109/ICCAD57390.2023.10323812},
  author={Liu, Mingjie and Pinckney, Nathaniel and Khailany, Brucek and Ren, Haoxing},
  booktitle={2023 IEEE/ACM International Conference on Computer Aided Design (ICCAD)},
  pages={1--8},
  year={2023},
  organization={IEEE}
}

@inproceedings{rtllm,
  title={{RTLLM}: An Open-Source Benchmark for Design RTL Generation with Large Language Model}, doi={10.1109/ASP-DAC58780.2024.10473904},
  author={Lu, Yao and Liu, Shang and Zhang, Qijun and Xie, Zhiyao},
  booktitle={2024 29th Asia and South Pacific Design Automation Conference (ASP-DAC)},
  pages={722--727},
  year={2024},
  organization={IEEE}
}

@inproceedings{vgen,
  title={Benchmarking large language models for automated verilog rtl code generation},
  author={Thakur, Shailja and Ahmad, Baleegh and Fan, Zhenxing and Pearce, Hammond and Tan, Benjamin and Karri, Ramesh and Dolan-Gavitt, Brendan and Garg, Siddharth},
  booktitle={2023 Design, Automation \& Test in Europe Conference \& Exhibition (DATE)},
  pages={1--6}, doi={10.23919/DATE56975.2023.10137086},
  year={2023}
}

@misc{hdlbits,
  author       = {{HDLBits}},
  title        = {{HDLBits} --- Verilog Practice},
  howpublished = {\url{https://hdlbits.01xz.net/wiki/Main_Page}},
  year         = {2024},
  note         = {Online HDL learning and practice platform}
}

@article{swebench,
  title={Swe-bench: Can language models resolve real-world github issues?},
  author={Jimenez, Carlos E and Yang, John and Wettig, Alexander and Yao, Shunyu and Pei, Kexin and Press, Ofir and Narasimhan, Karthik},
  journal={arXiv preprint arXiv:2310.06770},
  year={2023}
}

@inproceedings{rtlcoder,
  title={{RTLCoder}: Outperforming GPT-3.5 in Design RTL Generation with Our Open-Source Dataset and Lightweight Solution}, doi={10.1109/LAD62341.2024.10691788},
  author={Liu, Shang and Fang, Wenji and Lu, Yao and Zhang, Qijun and Zhang, Hongce and Xie, Zhiyao},
  booktitle={2024 IEEE LLM Aided Design Workshop (LAD)},
  pages={1--5},
  year={2024},
  organization={IEEE}
}

@article{verigen,
  title={Verigen: A large language model for verilog code generation},
  author={Thakur, Shailja and Ahmad, Baleegh and Pearce, Hammond and Tan, Benjamin and Dolan-Gavitt, Brendan and Karri, Ramesh and Garg, Siddharth},
  journal={ACM Transactions on Design Automation of Electronic Systems},
  volume={29},
  number={3},
  pages={1--31},
  year={2024},
  publisher={ACM New York, NY}
}

@inproceedings{rtlrepo,
  title={Rtl-repo: A benchmark for evaluating llms on large-scale rtl design projects},
  author={Allam, Ahmed and Shalan, Mohamed},
  booktitle={2024 IEEE LLM Aided Design Workshop (LAD)},
  pages={1--5},
  year={2024},
  organization={IEEE}
}

@article{autochip,
  title={Autochip: Automating hdl generation using llm feedback},
  author={Thakur, Shailja and Blocklove, Jason and Pearce, Hammond and Tan, Benjamin and Garg, Siddharth and Karri, Ramesh},
  journal={arXiv preprint arXiv:2311.04887},
  year={2023}
}

@inproceedings{origen,
  title={Origen: Enhancing rtl code generation with code-to-code augmentation and self-reflection},
  author={Cui, Fan and Yin, Chenyang and Zhou, Kexing and Xiao, Youwei and Sun, Guangyu and Xu, Qiang and Guo, Qipeng and Liang, Yun and Zhang, Xingcheng and Song, Demin and others},
  booktitle={Proceedings of the 43rd IEEE/ACM International Conference on Computer-Aided Design},
  pages={1--9},
  year={2024}
}

@article{chipnemo,
  title={Chipnemo: Domain-adapted llms for chip design},
  author={Liu, Mingjie and Ene, Teodor-Dumitru and Kirby, Robert and Cheng, Chris and Pinckney, Nathaniel and Liang, Rongjian and Alben, Jonah and Anand, Himyanshu and Banerjee, Sanmitra and Bayraktaroglu, Ismet and others},
  journal={arXiv preprint arXiv:2311.00176},
  year={2023}
}

@article{mtbench,
  title={Judging llm-as-a-judge with mt-bench and chatbot arena},
  author={Zheng, Lianmin and Chiang, Wei-Lin and Sheng, Ying and Zhuang, Siyuan and Wu, Zhanghao and Zhuang, Yonghao and Lin, Zi and Li, Zhuohan and Li, Dacheng and Xing, Eric and others},
  journal={Advances in neural information processing systems},
  volume={36},
  pages={46595--46623},
  year={2023}
}

@article{alpacaeval,
  title={Length-controlled alpacaeval: A simple way to debias automatic evaluators},
  author={Dubois, Yann and Galambosi, Bal{\'a}zs and Liang, Percy and Hashimoto, Tatsunori B},
  journal={arXiv preprint arXiv:2404.04475},
  year={2024}
}

@misc{iverilog,
  author       = {Stephen Williams},
  title        = {Icarus {Verilog}},
  howpublished = {\url{https://steveicarus.github.io/iverilog/}},
  year         = {2024},
  note         = {Open-source Verilog simulation and synthesis tool}
}

@inproceedings{yosys,
  title={Yosys-a free verilog synthesis suite},
  author={Wolf, Clifford and Glaser, Johann},
  booktitle={Proceedings of the 21st Austrian Workshop on Microelectronics (Austrochip)},
  url={https://yosyshq.net/yosys/files/yosys-austrochip2013.pdf},
  pages={47--52},  year={2013}
}

@misc{anthropic_model_cards,
  author       = {{Anthropic}},
  title        = {Claude Sonnet 4.6 System Card},
  howpublished = {\href{https://www-cdn.anthropic.com/78073f739564e986ff3e28522761a7a0b4484f84.pdf}{Anthropic PDF}},
  year         = {2026},
  note         = {Accessed: 2026-04-14}
}

@misc{openai_gpt52,
  author       = {{OpenAI}},
  title        = {Introducing {GPT-5.2}},
  howpublished = {\url{https://openai.com/index/introducing-gpt-5-2/}},
  year         = {2025},
  note         = {Accessed: 2026-04-14}
}

@article{openai_gptoss,
  title={gpt-oss-120b \& gpt-oss-20b model card},
  author={Agarwal, Sandhini and Ahmad, Lama and Ai, Jason and Altman, Sam and Applebaum, Andy and Arbus, Edwin and Arora, Rahul K and Bai, Yu and Baker, Bowen and Bao, Haiming and others},
  journal={arXiv preprint arXiv:2508.10925},
  year={2025}
}

@misc{google_gemini3,
  author       = {{Google}},
  title        = {A new era of intelligence with {Gemini} 3},
  howpublished = {\url{https://blog.google/products-and-platforms/products/gemini/gemini-3}},
  year         = {2025},
  note         = {Accessed: 2026-04-14}
}

@article{glm5,
  title={Glm-5: from vibe coding to agentic engineering},
  author={Zeng, Aohan and Lv, Xin and Hou, Zhenyu and Du, Zhengxiao and Zheng, Qinkai and Chen, Bin and Yin, Da and Ge, Chendi and Huang, Chenghua and Xie, Chengxing and others},
  journal={arXiv preprint arXiv:2602.15763},
  year={2026}
}

@misc{glm47,
  author       = {{Z.ai}},
  title        = {{GLM-4.7}: Advancing the Coding Capability},
  howpublished = {\url{https://z.ai/blog/glm-4.7}},
  year         = {2025},
  note         = {Accessed: 2026-04-14}
}

@article{Qwen3-Coder-Next,
    title={Qwen3-Coder-Next Technical Report},
    author={Ruisheng Cao and Mouxiang Chen and Jiawei Chen and Zeyu Cui and Yunlong Feng and Binyuan Hui and Yuheng Jing and Kaixin Li and Mingze Li and Junyang Lin and Zeyao Ma and Kashun Shum and Xuwu Wang and Jinxi Wei and Jiaxi Yang and Jiajun Zhang and Lei Zhang and Zongmeng Zhang and Wenting Zhao and Fan Zhou},
    journal={arXiv preprint arXiv:2603.00729},
    year={2026},
}

@misc{alibaba_qwen35,
    title  = {{Qwen3.5}: Towards Native Multimodal Agents},
    author = {{Qwen Team}},
    year   = {2026},
    howpublished = {\url{https://qwen.ai/blog?id=qwen3.5}},
    note         = {Accessed: 2026-04-14}
}

@article{qwen3_vl,
  title={Qwen3-vl technical report},
  author={Bai, Shuai and Cai, Yuxuan and Chen, Ruizhe and Chen, Keqin and Chen, Xionghui and Cheng, Zesen and Deng, Lianghao and Ding, Wei and Gao, Chang and Ge, Chunjiang and others},
  journal={arXiv preprint arXiv:2511.21631},
  year={2025}
}

@article{gemma3,
  title={{Gemma 3} Technical Report},
  author={{Gemma Team}},
  journal={arXiv preprint arXiv:2503.19786},
  year={2025}
}

@article{deepseek_v3,
  title={Deepseek-v3 technical report},
  author={Liu, Aixin and Feng, Bei and Xue, Bing and Wang, Bingxuan and Wu, Bochao and Lu, Chengda and Zhao, Chenggang and Deng, Chengqi and Zhang, Chenyu and Ruan, Chong and others},
  journal={arXiv preprint arXiv:2412.19437},
  year={2024}
}

@article{deepseek_v32,
  title={Deepseek-v3.2: Pushing the frontier of open large language models},
  author={Liu, Aixin and Mei, Aoxue and Lin, Bangcai and Xue, Bing and Wang, Bingxuan and Xu, Bingzheng and Wu, Bochao and Zhang, Bowei and Lin, Chaofan and Dong, Chen and others},
  journal={arXiv preprint arXiv:2512.02556},
  year={2025}
}

@misc{minimax_m21,
  author       = {{MiniMax}},
  title        = {MiniMax-M2.1},
  howpublished = {\url{https://github.com/MiniMax-AI/MiniMax-M2.1}},
  year         = {2025},
  note         = {Accessed: 2026-04-14}
}

@misc{minimax_m25,
  author       = {{MiniMax}},
  title        = {MiniMax-M2.5},
  howpublished = {\url{https://huggingface.co/MiniMaxAI/MiniMax-M2.5}},
  year         = {2026},
  note         = {Accessed: 2026-04-14}
}

@misc{bytedance_seed_oss,
  author={ByteDance Seed Team},
  title={Seed-OSS Open-Source Models},
  year={2025},
  howpublished={\url{https://github.com/ByteDance-Seed/seed-oss}}
}

@article{iquest_coder_v1,
  title={Iquest-coder-v1 technical report},
  author={Yang, Jian and Zhang, Wei and Guo, Shawn and Ye, Zhengmao and Jing, Lin and Liu, Shark and Li, Yizhi and Wu, Jiajun and Liu, Cening and Ma, X and others},
  journal={arXiv preprint arXiv:2603.16733},
  year={2026}
}

@article{yang2025code,
  title={From code foundation models to agents and applications: A comprehensive survey and practical guide to code intelligence},
  author={Yang, Jian and Liu, Xianglong and Lv, Weifeng and Deng, Ken and Guo, Shawn and Jing, Lin and Li, Yizhi and Liu, Shark and Luo, Xianzhen and Luo, Yuyu and others},
  journal={arXiv preprint arXiv:2511.18538},
  year={2025}
}

@article{kimi_k25,
  title={Kimi K2.5: Visual Agentic Intelligence},
  author={{Kimi Team} and Bai, Tongtong and Bai, Yifan and Bao, Yiping and Cai, SH and Cao, Yuan and Charles, Y and Che, HS and Chen, Cheng and Chen, Guanduo and others},
  journal={arXiv preprint arXiv:2602.02276},
  year={2026}
}

@article{yang2026incoder,
  title={{InCoder-32B}: Code Foundation Model for Industrial Scenarios},
  author={Yang, Jian and Zhang, Wei and Wu, Jiajun and Cheng, Junhang and others},
  journal={arXiv preprint arXiv:2603.16790},
  year={2026},
  doi={10.48550/arXiv.2603.16790}
}

@article{wu2026terminaltraj,
  title={Large-Scale Terminal Agentic Trajectory Generation from Dockerized Environments},
  author={Wu, Siwei and Li, Yizhi and Song, Yuyang and Zhang, Wei and Wang, Yang and Batista-Navarro, Riza and Yang, Xian and Tang, Mingjie and Dai, Bryan and Yang, Jian and Lin, Chenghua},
  journal={arXiv preprint arXiv:2602.01244},
  year={2026},
  doi={10.48550/arXiv.2602.01244}
}

@inproceedings{liu2026mdeval,
  title={{MdEval}: Massively Multilingual Code Debugging},
  author={Liu, Shukai and Chai, Linzheng and Yang, Jian and Shi, Jiajun and Zhu, He and Wang, Liran and Ke, Jin and Zhang, Wei and others},
  booktitle={Findings of the Association for Computational Linguistics: ACL 2026},
  pages={20780--20797},
  year={2026},
  doi={10.18653/v1/2026.findings-acl.1041}
}

@inproceedings{zhang2025turning,
  title={Turning the Tide: Repository-based Code Reflection},
  author={Zhang, Wei and Yang, Jian and Yang, Jiaxi and Wang, Ya and Li, Zhoujun and Cui, Zeyu and Hui, Binyuan and Lin, Junyang},
  booktitle={Findings of the Association for Computational Linguistics: EMNLP 2025},
  pages={7148--7164},
  year={2025},
  doi={10.18653/v1/2025.findings-emnlp.377}
}

@inproceedings{chai2026diagrams,
  title={From Diagrams to Code: Multilingual Programming with Visual Design},
  author={Chai, Linzheng and Yang, Jian and Liu, Shukai and Zhang, Wei and Wang, Liran and Jin, Ke and Sun, Tao and Liu, Congnan and Zhang, Chenchen and Zhu, Hualei and Liu, Jiaheng and Wu, Xianjie and Zhang, Ge and Liu, Tianyu and Li, Zhoujun},
  booktitle={Proceedings of the 43rd International Conference on Machine Learning},
  series={Proceedings of Machine Learning Research},
  volume={306},
  pages={12383--12423},
  year={2026},
  publisher={PMLR}, url={https://proceedings.mlr.press/v306/chai26b.html}
}

@inproceedings{zhang2026vgamegym,
  title={{V-GameGym}: Visual Game Generation for Code Large Language Models},
  author={Zhang, Wei and Yang, Jian and Tao, Renshuai and Chai, Linzheng and Guo, Shuyue and Wu, Jiajun and Chen, Xiaoming and Cui, Ganqu and Ding, Ning and Xu, Xander and Wei, Hu and Zhou, Bowen},
  booktitle={Findings of the Association for Computational Linguistics: ACL 2026},
  pages={5613--5641},
  year={2026},
  doi={10.18653/v1/2026.findings-acl.276}
}

@inproceedings{zhang2025adc,
  title={{ADC}: Enhancing Function Calling Via Adversarial Datasets and Code Line-Level Feedback},
  author={Zhang, Wei and Zhang, Yi and Zhu, Li and Jia, Qianghuai and Jiang, Feijun and Guo, Hongcheng and Li, Zhoujun and Zhou, Mengping},
  booktitle={2025 IEEE International Conference on Acoustics, Speech and Signal Processing (ICASSP)},
  pages={1--5},
  year={2025},
  doi={10.1109/ICASSP49660.2025.10888405}
}

@inproceedings{zhang2024mabc,
  title={{mABC}: Multi-Agent Blockchain-inspired Collaboration for Root Cause Analysis in Micro-Services Architecture},
  author={Zhang, Wei and Guo, Hongcheng and Yang, Jian and Tian, Zhoujin and Zhang, Yi and Yan, Chaoran and Li, Zhoujun and Li, Tongliang and Shi, Xu and Zheng, Liangfan and Zhang, Bo},
  booktitle={Findings of the Association for Computational Linguistics: EMNLP 2024},
  pages={4017--4033},
  year={2024},
  doi={10.18653/v1/2024.findings-emnlp.232}
}

@article{yang2025agrosql,
  title={{AGRO-SQL}: Agentic Group-Relative Optimization with High-Fidelity Data Synthesis},
  author={Yang, Cehua and Xiao, Dongyu and Lin, Junming and Song, Yuyang and Yan, Hanxu and Guo, Shawn and Zhang, Wei and Yang, Jian and Tang, Mingjie and Dai, Bryan},
  journal={arXiv preprint arXiv:2512.23366},
  year={2025},
  doi={10.48550/arXiv.2512.23366}
}
\bibliographystyle{plain}

\clearpage
\appendix

\section{Additional Results}
\label{app:additional}

\subsection{Evaluated Models}
\label{app:models}

\autoref{tab:models} lists the 28 evaluated models and their organizations.

\begin{table*}[!ht]
\centering
\caption{Evaluated models and organizations. Public model pages or release notes are cited in the bibliography~\citep{anthropic_model_cards,openai_gpt52,openai_gptoss,google_gemini3,glm5,glm47,Qwen3-Coder-Next,alibaba_qwen35,deepseek_v3,deepseek_v32,kimi_k2,kimi_k25,minimax_m21,minimax_m25,bytedance_seed_oss}.}
\label{tab:models}
\resizebox{0.85\textwidth}{!}{%
\begin{tabular}{rll@{\hspace{4mm}}rll}
\toprule
\textbf{\#} & \textbf{Model} & \textbf{Organization} &
\textbf{\#} & \textbf{Model} & \textbf{Organization} \\
\midrule
1  & Claude Sonnet 4.6       & Anthropic   & 15 & Qwen3.5-4B              & Alibaba \\
2  & GPT-5.2                 & OpenAI      & 16 & Qwen3.5-9B              & Alibaba \\
3  & GPT-OSS-120B            & OpenAI      & 17 & Qwen3.5-27B             & Alibaba \\
4  & GPT-OSS-20B             & OpenAI      & 18 & Qwen3.5-397B-A17B       & Alibaba \\
5  & Gemini 3 Pro Preview    & Google      & 19 & DeepSeek-V3.1-Terminus  & DeepSeek \\
6  & GLM-5                   & Zhipu AI    & 20 & DeepSeek-V3.2           & DeepSeek \\
7  & GLM-4.7                 & Zhipu AI    & 21 & Kimi-K2-Instruct        & Moonshot AI \\
8  & Qwen3-Coder-480B-A35B-Instruct & Alibaba     & 22 & Kimi-K2-Thinking        & Moonshot AI \\
9  & Qwen3-Coder-30B-A3B-Instruct & Alibaba     & 23 & Kimi-K2.5               & Moonshot AI \\
10 & Qwen3-Coder-Next        & Alibaba     & 24 & MiniMax-M2.1            & MiniMax \\
11 & Qwen3-Next-80B-A3B-Instruct & Alibaba     & 25 & MiniMax-M2.5            & MiniMax \\
12 & Qwen3-Next-80B-A3B-Thinking & Alibaba     & 26 & Seed-OSS-36B            & ByteDance \\
13 & Qwen3.5-0.8B            & Alibaba     & 27 & Verilog-32B-Instruct    & Ours        \\
14 & Qwen3.5-2B              & Alibaba     & 28 & Verilog-32B-Thinking    & Ours        \\
\bottomrule
\end{tabular}
}
\end{table*}

\subsection{Overall Ranking Visualization}

\begin{figure*}[h]
\centering
\includegraphics[width=1.0\textwidth]{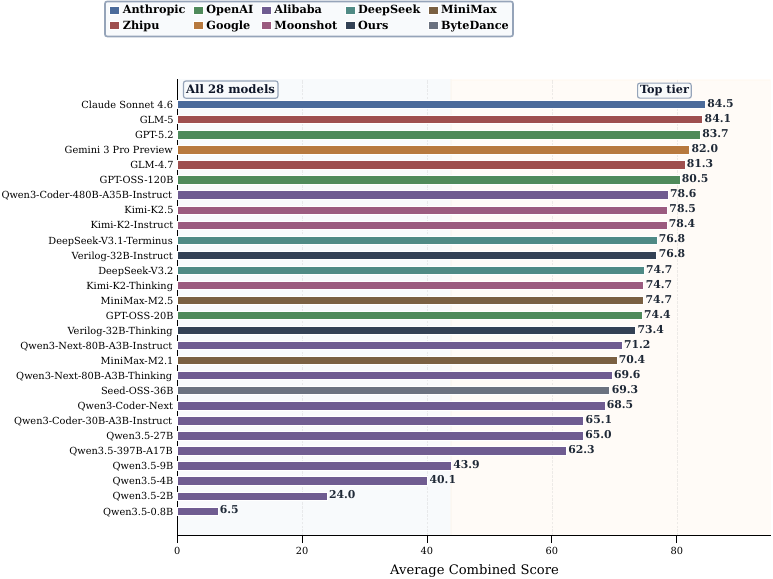}
\caption{Combined scores of all 28 models, sorted by overall performance. Colors denote model organization. The top three models cluster near 84.}
\label{fig:main_results}
\end{figure*}

\autoref{fig:main_results} provides a bar-chart view of the overall ranking in \autoref{tab:main_results}.

\clearpage

\subsection{Full Per-Level Breakdown}

\autoref{tab:full_level_breakdown} provides the complete per-level combined scores for all 28 models; \autoref{fig:level_heatmap} in the main text visualizes the same data as a heatmap. Qwen3-Next-80B-A3B-Thinking is scored on 567 problems because one L4 run timed out.

\begin{table*}[!ht]
\centering
\tiny
\setlength{\tabcolsep}{3pt}
\setlength{\abovecaptionskip}{0pt}
\setlength{\belowcaptionskip}{7pt}
\caption{Full per-tier combined scores for all 28 models. L4+ merges the 92 system-level tasks with the three expert-scale stress tests.}
\label{tab:full_level_breakdown}
\resizebox{0.75\textwidth}{!}{%
\begin{tabular}{lcccc}
\toprule
\textbf{Model} & \textbf{L1 (233)} & \textbf{L2 (134)} & \textbf{L3 (106)} & \textbf{L4+ (95)} \\
\midrule
Claude Sonnet 4.6     & 87.5 & 89.3 & 85.5 & 69.4 \\
GLM-5                 & 87.0 & 88.1 & 84.2 & 71.2 \\
GPT-5.2               & 89.0 & 85.9 & 83.5 & 68.2 \\
Gemini 3 Pro Preview  & 86.1 & 90.8 & 83.2 & 58.3 \\
GLM-4.7               & 85.1 & 88.8 & 79.9 & 62.6 \\
GPT-OSS-120B          & 86.6 & 87.8 & 76.8 & 59.2 \\
Qwen3-Coder-480B-A35B-Instruct & 85.9 & 86.3 & 73.8 & 55.1 \\
Kimi-K2.5             & 86.6 & 86.2 & 73.2 & 53.5 \\
Kimi-K2-Instruct      & 84.2 & 85.9 & 75.9 & 56.5 \\
Verilog-32B-Instruct  & 83.7 & 85.6 & 70.5 & 54.5 \\
DeepSeek-V3.1-Terminus & 85.5 & 81.8 & 70.7 & 55.2 \\
DeepSeek-V3.2         & 83.7 & 78.6 & 67.9 & 54.9 \\
Kimi-K2-Thinking      & 84.4 & 86.0 & 70.2 & 39.9 \\
MiniMax-M2.5          & 80.0 & 83.0 & 67.0 & 58.5 \\
GPT-OSS-20B           & 81.8 & 85.3 & 63.6 & 53.2 \\
Verilog-32B-Thinking  & 79.1 & 83.8 & 68.0 & 50.7 \\
Qwen3-Next-80B-A3B-Instruct & 79.5 & 83.7 & 57.5 & 48.5 \\
MiniMax-M2.1          & 78.8 & 84.5 & 59.3 & 42.3 \\
Qwen3-Next-80B-A3B-Thinking & 77.8 & 83.8 & 60.7 & 39.3 \\
Seed-OSS-36B          & 77.3 & 83.0 & 58.1 & 42.5 \\
Qwen3-Coder-Next      & 77.8 & 77.9 & 59.1 & 42.7 \\
Qwen3-Coder-30B-A3B-Instruct & 77.8 & 70.9 & 52.9 & 39.2 \\
Qwen3.5-27B           & 75.2 & 80.9 & 54.9 & 29.0 \\
Qwen3.5-397B-A17B     & 78.9 & 52.6 & 60.3 & 37.5 \\
Qwen3.5-9B            & 57.9 & 55.6 & 28.4 & 10.2 \\
Qwen3.5-4B            & 52.9 & 46.7 & 24.7 & 16.5 \\
Qwen3.5-2B            & 36.5 & 22.9 & 11.3 &  8.6 \\
Qwen3.5-0.8B          &  7.8 &  6.3 &  4.9 &  5.6 \\
\bottomrule
\end{tabular}
}
\end{table*}

\subsection{Conditional Quality Ranking (full table)}
\label{app:qual_cond}

\autoref{tab:qual_cond} pairs each public model's full-benchmark functional rank (\textsc{func}) with its conditional-quality rank (\textsc{qual}$_{\text{cond}}$, mean artifact score restricted to simulation-passing submissions). Spearman $\rho(\textsc{func}, \textsc{qual}_{\text{cond}}) = 0.37$ over 26 public models on the full benchmark and $0.67$ on the L3--L4+ slice; the analysis is referenced in the Conditional Quality Ranking paragraph of \autoref{sec:analysis}.

\begin{table}[!ht]
\centering
\small
\caption{Top-10 public models by full-benchmark \textsc{func} rank shown alongside their \textsc{qual}$_{\text{cond}}$ rank.}
\label{tab:qual_cond}
\begin{tabular}{@{}lcc@{}}
\toprule
\textbf{Model} & \textbf{\textsc{func} rank} & \textbf{\textsc{qual}$_{\text{cond}}$ rank} \\
\midrule
Claude Sonnet 4.6              &  1 & 12 \\
GLM-5                          &  2 &  5 \\
GPT-5.2                        &  3 &  4 \\
Gemini 3 Pro Preview           &  4 &  2 \\
GLM-4.7                        &  5 &  7 \\
GPT-OSS-120B                   &  6 & 10 \\
Qwen3-Coder-480B-A35B-Instruct &  7 & 23 \\
Kimi-K2.5                      &  8 &  6 \\
Kimi-K2-Instruct               &  9 & 16 \\
DeepSeek-V3.1-Terminus         & 10 & 17 \\
\bottomrule
\end{tabular}
\end{table}

\subsection{Three-Judge Triangulation: Visualizations and Common-Set Ranking}
\label{app:three_judge}

\begin{figure}[!ht]
\centering
\includegraphics[width=0.65\linewidth]{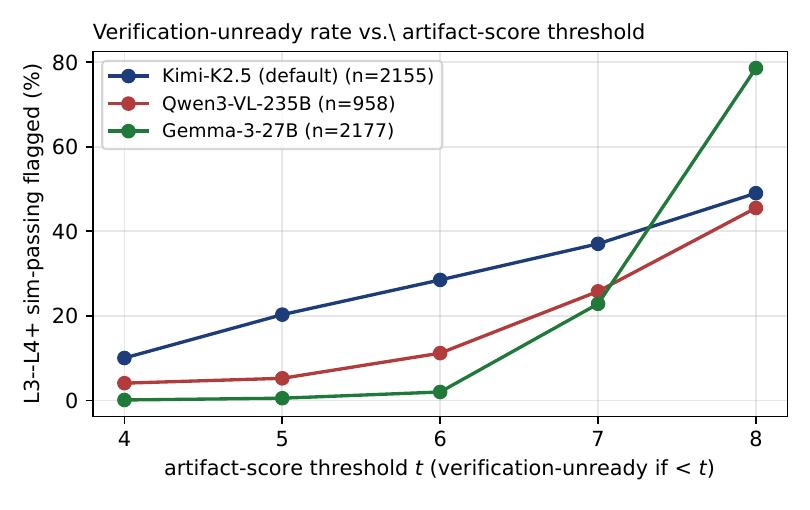}
\caption{Review-needed rate (fraction of L3--L4+ sim-passing submissions with artifact score below threshold $t$) under each of the three VLM judges. Trend is monotone and consistent across judges; absolute calibration differs (per-judge thresholds in \autoref{sec:analysis}).}
\label{fig:threshold_sweep}
\end{figure}

The three artifact-level VLM judges (Kimi-K2.5 / Moonshot, Qwen3-VL-235B-A22B-Instruct / Alibaba, Gemma-3-27B-IT / Google) are run independently on the full benchmark (26 public models $\times$ 568 problems = 14{,}768 planned model--problem evaluations per additional judge, before missing runs and retries; 96.9\% Gemma valid response rate after retries). \autoref{fig:per_tier_qc} (in \autoref{sec:analysis}) visualizes the per-tier conditional-quality cliff under the default Kimi-K2.5 judge. \autoref{fig:threshold_sweep} reports the review-needed rate as a function of artifact-score threshold under each of the three judges; the qualitative trend is monotone across judges, while absolute rates differ because per-judge score distributions differ (Gemma compresses high, Kimi compresses moderately).

\autoref{tab:common_set_qc} reports the sample-bias-controlled common-set \textsc{qual}$_{\text{cond}}$ ranking used in the \emph{Conditional Quality Ranking} paragraph of \autoref{sec:analysis}: the 290 problems on which all top-10 functional models pass simulation under the default Kimi-K2.5 judge. Bootstrap 95\% rank confidence intervals (10{,}000 resamples) overlap inside the top-9, so the table supports a broad high-quality cluster rather than a resolved within-cluster ordering.

\begin{table}[!ht]
\centering
\small
\caption{Sample-bias-controlled common-set \textsc{qual}$_{\text{cond}}$ for the top-10 functional models (290-problem set under the default Kimi-K2.5 judge; all 10 models sim-pass on each).}
\label{tab:common_set_qc}
\begin{tabular}{@{}clcc@{}}
\toprule
\textbf{Rank} & \textbf{Model} & \textbf{\textsc{qual}$_{\text{cond}}$ (1--10)} & \textbf{95\% bootstrap CI on rank} \\
\midrule
 1 & GLM-5                          & 8.428 & [1, 5]   \\
 2 & GPT-5.2                        & 8.402 & [1, 6]   \\
 3 & Gemini~3~Pro Preview           & 8.402 & [1, 6]   \\
 4 & Kimi-K2.5                      & 8.341 & [1, 8]   \\
 5 & GLM-4.7                        & 8.319 & [2, 8]   \\
 6 & GPT-OSS-120B                   & 8.296 & [3, 9]   \\
 7 & Claude Sonnet~4.6              & 8.287 & [3, 9]   \\
 8 & Kimi-K2-Thinking               & 8.283 & [3, 9]   \\
 9 & Kimi-K2-Instruct               & 8.197 & [6, 9]   \\
10 & Qwen3-Coder-480B-A35B-Instruct & 8.029 & [10, 10] \\
\bottomrule
\end{tabular}
\end{table}

\subsection{Full Bootstrap Confidence Intervals}
\label{app:full_bootstrap_ci}

\autoref{tab:full_bootstrap_ci} extends the top-5 bootstrap summary in Table~\ref{tab:bootstrap_ci} to all 28 evaluated models. Each row reports the point-estimate combined score from \autoref{tab:main_results} alongside a 95\% bootstrap confidence interval from 10{,}000 resamples over problem IDs (567 for Qwen3-Next-80B-A3B-Thinking, whose one L4 timeout is excluded from both the point estimate and the resampling distribution). These marginal intervals indicate that leading-model differences are small relative to resampling uncertainty, while large mid- and tail-end gaps are much larger; they are not used as formal pairwise hypothesis tests.

\begin{table}[!ht]
\centering
\small
\caption{95\% bootstrap confidence intervals (10{,}000 resamples) on combined score for all 28 models. Models listed in the paper-table order. Point estimate matches \autoref{tab:main_results}.}
\label{tab:full_bootstrap_ci}
\resizebox{0.6\textwidth}{!}{%
\begin{tabular}{lcc}
\toprule
\textbf{Model} & \textbf{Comb.} & \textbf{95\% CI} \\
\midrule
Claude Sonnet 4.6              & 84.5 & [82.9, 86.1] \\
GPT-5.2                        & 83.7 & [81.9, 85.5] \\
Gemini 3 Pro Preview           & 82.0 & [79.8, 84.2] \\
Kimi-K2.5                      & 78.5 & [75.9, 81.0] \\
Kimi-K2-Instruct               & 78.4 & [76.2, 80.5] \\
Kimi-K2-Thinking               & 74.7 & [72.0, 77.4] \\
GLM-5                          & 84.1 & [82.3, 85.9] \\
DeepSeek-V3.1-Terminus         & 76.8 & [74.4, 79.1] \\
DeepSeek-V3.2                  & 74.7 & [72.2, 77.2] \\
Qwen3-Coder-480B-A35B-Instruct & 78.6 & [76.4, 80.7] \\
Qwen3.5-397B-A17B              & 62.3 & [59.1, 65.5] \\
MiniMax-M2.1                   & 70.4 & [67.6, 73.1] \\
MiniMax-M2.5                   & 74.7 & [72.3, 77.1] \\
GLM-4.7                        & 81.3 & [79.1, 83.2] \\
GPT-OSS-120B                   & 80.5 & [78.4, 82.6] \\
Qwen3-Coder-Next               & 68.5 & [65.7, 71.2] \\
Qwen3-Next-80B-A3B-Instruct    & 71.2 & [68.6, 73.8] \\
Qwen3-Next-80B-A3B-Thinking    & 69.6 & [66.8, 72.4] \\
Seed-OSS-36B                   & 69.3 & [66.4, 72.1] \\
Qwen3-Coder-30B-A3B-Instruct   & 65.1 & [62.3, 67.9] \\
Qwen3.5-27B                    & 65.0 & [61.8, 68.3] \\
GPT-OSS-20B                    & 74.4 & [71.8, 77.0] \\
Qwen3.5-9B                     & 43.9 & [40.5, 47.4] \\
Qwen3.5-4B                     & 40.1 & [36.9, 43.3] \\
Qwen3.5-2B                     & 23.9 & [21.3, 26.5] \\
Qwen3.5-0.8B                   &  6.5 & [ 5.9,  7.2] \\
\midrule
Verilog-32B-Instruct           & 76.8 & [74.6, 79.0] \\
Verilog-32B-Thinking           & 73.4 & [70.9, 75.8] \\
\bottomrule
\end{tabular}
}
\end{table}

\subsection{L4 and L5 Separated Results}
\label{app:l4l5_split}

Because the main text merges L4 (92~tasks) and L5 (3~tasks) into L4+, \autoref{tab:l4l5_split} reports them separately for transparency. The three L5 expert-scale tasks (dual-core SoC, pipelined RISC-V CPU, minimal SoC integration) are too few for stable ranking comparisons but are included as illustrative stress tests.

\begin{table}[!ht]
\centering
\small
\setlength{\abovecaptionskip}{0pt}
\setlength{\belowcaptionskip}{7pt}
\caption{Combined scores for L4 (92~tasks) and L5 (3~tasks) separately, top-8 models.}
\label{tab:l4l5_split}
\resizebox{0.6\textwidth}{!}{%
\begin{tabular}{lccc}
\toprule
\textbf{Model} & \textbf{L4 (92)} & \textbf{L5 (3)} & \textbf{L4+ (95)} \\
\midrule
Claude Sonnet 4.6    & 71.3 & 12.7 & 69.4 \\
GLM-5                & 73.2 & 12.3 & 71.2 \\
GPT-5.2              & 69.7 & 23.0 & 68.2 \\
Gemini 3 Pro Preview & 59.7 & 15.1 & 58.3 \\
GLM-4.7              & 64.3 & 10.7 & 62.6 \\
GPT-OSS-120B         & 60.6 & 16.3 & 59.2 \\
Qwen3-Coder-480B     & 56.6 &  9.1 & 55.1 \\
Kimi-K2.5            & 55.1 &  5.3 & 53.5 \\
\bottomrule
\end{tabular}
}
\end{table}

\clearpage
\subsection{Per-Task Bundle Schema}
\label{app:bundle_schema}

\begin{figure}[h]
\centering
\resizebox{\textwidth}{!}{%
\begin{tcolorbox}[
  enhanced,
  width=0.95\columnwidth,
  colback=white,
  colframe=TaskBoxFrame!85!black,
  boxrule=0.75pt,
  arc=6pt,
  left=4pt,
  right=4pt,
  top=4pt,
  bottom=4pt
]
{\small\bfseries Per-Task Bundle Schema}
\par\vspace{3pt}
\begin{tcbraster}[
  raster columns=14,
  raster column skip=2pt,
  raster row skip=0pt,
  raster equal height=rows,
  raster left skip=0pt,
  raster right skip=0pt
]
\begin{tcolorbox}[
  enhanced,
  raster multicolumn=3,
  colback=RoyalBlue!4,
  colframe=RoyalBlue!65!black,
  colbacktitle=RoyalBlue!10,
  coltitle=RoyalBlue!85!black,
  title={\texttt{problem.md}},
  fonttitle=\bfseries\scriptsize,
  boxrule=0.75pt,
  arc=5pt,
  left=2pt,
  right=2pt,
  top=2.5pt,
  bottom=2.5pt
]
\scriptsize
\textbf{Task brief}
\par\vspace{1pt}
Functionality, timing, and interface.
\end{tcolorbox}
\begin{tcolorbox}[
  enhanced,
  raster multicolumn=4,
  colback=ForestGreen!4,
  colframe=ForestGreen!60!black,
  colbacktitle=ForestGreen!10,
  coltitle=ForestGreen!80!black,
  title={\texttt{config.yaml}},
  fonttitle=\bfseries\scriptsize,
  boxrule=0.75pt,
  arc=5pt,
  left=2pt,
  right=2pt,
  top=2.5pt,
  bottom=2.5pt
]
\scriptsize
\textbf{Interface metadata}
\par\vspace{1pt}
Module name, ports, widths, and eval settings.
\end{tcolorbox}
\begin{tcolorbox}[
  enhanced,
  raster multicolumn=4,
  colback=BrickRed!4,
  colframe=BrickRed!65!black,
  colbacktitle=BrickRed!10,
  coltitle=BrickRed!80!black,
  title={\texttt{testbench.v}},
  fonttitle=\bfseries\scriptsize,
  boxrule=0.75pt,
  arc=5pt,
  left=2pt,
  right=2pt,
  top=2.5pt,
  bottom=2.5pt
]
\scriptsize
\textbf{Execution harness}
\par\vspace{1pt}
Test vectors, DUT checks, and pass/fail logic.
\end{tcolorbox}
\begin{tcolorbox}[
  enhanced,
  raster multicolumn=3,
  colback=black!1,
  colframe=black!45,
  colbacktitle=black!8,
  coltitle=black!75,
  title={\texttt{reference.v} (held out)},
  fonttitle=\bfseries\scriptsize,
  boxrule=0.75pt,
  arc=5pt,
  left=2pt,
  right=2pt,
  top=2.5pt,
  bottom=2.5pt
]
\scriptsize
\textbf{Validation anchor}
\par\vspace{1pt}
Maintained for construction checks.
\end{tcolorbox}
\end{tcbraster}
\end{tcolorbox}%
}
\caption{Public task-bundle schema and validation anchor. The public dataset contains \texttt{problem.md}, \texttt{config.yaml}, and \texttt{testbench.v}; verified \texttt{reference.v} files are maintained for construction-time checks and excluded from the default public package.}
\label{fig:problem_format}
\end{figure}
\FloatBarrier

\subsection{Representative Task Examples}
\label{app:representative_cases}

\autoref{fig:representative_cases} showcases two contrasting examples that bracket the benchmark span. The first is a lightweight L2 counter with local control logic, and the second is a top-end system-scale challenge that stresses architecture, memory hierarchy, and cross-module coordination. Together they illustrate how \benchmark moves from simple sequential RTL exercises to full hardware subsystems.

\begin{figure}[h]
\centering
\begin{tcolorbox}[
  enhanced,
  width=0.98\columnwidth,
  colback=TaskBoxBG,
  colframe=TaskBoxFrame,
  boxrule=0.8pt,
  arc=7pt,
  left=5pt,
  right=5pt,
  top=5pt,
  bottom=5pt
]
{\small\bfseries Representative Tasks Across the Benchmark}
\par\vspace{4pt}
\begin{tcbraster}[
  raster columns=5,
  raster column skip=4pt,
  raster equal height=rows,
  raster left skip=0pt,
  raster right skip=0pt
]
\begin{tcolorbox}[
  enhanced,
  raster multicolumn=2,
  colback=white,
  colframe=TaskCool!65!black,
  colbacktitle=TaskCool!10,
  coltitle=TaskCool!80!black,
  title={L2 Counter Design},
  fonttitle=\bfseries\small,
  boxrule=0.75pt,
  arc=6pt,
  left=4pt,
  right=4pt,
  top=4pt,
  bottom=4pt
]
\footnotesize
\colorbox{TaskCool!10}{\strut\scriptsize\hspace{4pt}\textbf{Level L2}\hspace{4pt}}
\hspace{3pt}
\colorbox{TaskCool!10}{\strut\scriptsize\hspace{4pt}Local control logic\hspace{4pt}}
\par\vspace{4pt}
\textbf{Brief.} Design a 4-bit up counter with synchronous reset.
\par\vspace{3pt}
\textbf{Execution check.} The first-pass RTL must compile cleanly and pass the full reference testbench.
\par\vspace{3pt}
\textbf{Design signal.} This task still exposes sequential logic hygiene, style, and structure.
\end{tcolorbox}
\begin{tcolorbox}[
  enhanced,
  raster multicolumn=3,
  colback=white,
  colframe=TaskWarm!70!black,
  colbacktitle=TaskWarm!10,
  coltitle=TaskWarm!80!black,
  title={Top-End System Challenge},
  fonttitle=\bfseries\small,
  boxrule=0.75pt,
  arc=6pt,
  left=4pt,
  right=4pt,
  top=4pt,
  bottom=4pt
]
\footnotesize
\colorbox{TaskWarm!12}{\strut\scriptsize\hspace{4pt}\textbf{Top-end slice}\hspace{4pt}}
\hspace{3pt}
\colorbox{TaskWarm!12}{\strut\scriptsize\hspace{4pt}System integration\hspace{4pt}}
\par\vspace{4pt}
\textbf{Brief.} Design a dual-core out-of-order RV32I SoC with MESI coherence, SV32 virtual memory, atomic operations, interrupts, and shared L2 arbitration.
\par\vspace{3pt}
\textbf{Execution check.} The exposed interface includes both functional signals and debugging counters such as TLB and L2 misses.
\par\vspace{3pt}
\textbf{Design signal.} Success depends on coordinating memory hierarchy, timing, and subsystem interaction in one coherent artifact.
\end{tcolorbox}
\end{tcbraster}
\end{tcolorbox}
\caption{Representative tasks in \benchmark. The L2 card illustrates lightweight first-pass RTL generation on local control logic, while the upper-end card illustrates a system-scale design that stresses architecture, memory hierarchy, and cross-module coordination. Together they bracket the benchmark from simple counters to full hardware subsystems.}
\label{fig:representative_cases}
\end{figure}

\section{Data and Code Availability}
\label{app:release}

The public release separates licensing by artifact: benchmark data bundles are released under \textbf{CC~BY~4.0}, while the evaluation code is released under \textbf{Apache~2.0}. The release contains standardized public task bundles (the three-file schema in \autoref{fig:problem_format}), benchmark-side execution harnesses, Agent Harbor evaluation scripts, prompt templates, aggregate result tables, and the documentation needed to reproduce the public portions of the reported comparisons. Reference RTL was used for construction-time harness validation and is excluded from the default public dataset.

\textbf{Access (permanent public links).}
\begin{itemize}[nosep,leftmargin=*]
  \item \textbf{Benchmark and evaluation code:} \url{https://github.com/zwpride/VeriScope}
  \item \textbf{Dataset (Harvard Dataverse):} \url{https://doi.org/10.7910/DVN/IZOTLO}
  \item \textbf{Verilog-32B-Instruct (public release: IndustrialCoder):} \url{https://huggingface.co/Multilingual-Multimodal-NLP/IndustrialCoder}
  \item \textbf{Verilog-32B-Thinking (public release: IndustrialCoder-Thinking):} \url{https://huggingface.co/Multilingual-Multimodal-NLP/IndustrialCoder-Thinking}
\end{itemize}
\textbf{Release version:} v1.0 (the review mirrors and the post-acceptance public release share the same v1.0 snapshot).

\textbf{Dataset metadata.}
The release includes a structured dataset card (\texttt{DATASET\_STRUCTURE.md}),
machine-readable Croissant metadata (\texttt{croissant.json}), an evaluated-tier
mapping file (\texttt{evaluated\_tiers.csv}) that binds public bundle paths to the
tiers used in the paper, and a Responsible AI documentation file (\texttt{RAI.md})
covering intended use, out-of-scope uses, and known limitations.

\textbf{Reproduction.}
Python dependencies are pinned in \texttt{requirements.txt} at the repository root.
The evaluation harness requires \textbf{Icarus Verilog~12.0}, \textbf{Yosys~0.33}, and
\textbf{Verilator~5.020} (or later compatible releases) for functional execution and backend validation.
Step-by-step reproduction commands for the main experiments are provided in
\texttt{REPRODUCIBILITY.md}. The following two-task smoke test checks the public interface and functional execution; it does not reproduce the full L3--L4+ experiment.
\begin{lstlisting}[language=bash,basicstyle=\ttfamily\scriptsize,breaklines=true]
pip install -r requirements.txt
python scripts/run_public_eval.py --problems data/public_subset \
  --predictions examples/sample_predictions.json \
  --output outputs/sample_eval.json --mode functional
\end{lstlisting}

\textbf{Reproducibility scope.} The public bundles and harness support functional evaluation of supplied predictions. To evaluate L3--L4+, use the evaluated-tier mapping to select all 201 tasks (106 L3 plus 95 L4+), rather than the two-task smoke test. Recreating generation and multimodal judging additionally requires the specified models, prompts, tool versions, and credentials. The two calibration checkpoints are hosted separately at the Hugging Face links above under Apache~2.0. Exact score reproduction requires matching the evaluated weight revision and the stated decoding/judging protocol; current model-card scores are not substituted for the results reported here.
Results for closed-API models (Claude Sonnet~4.6, GPT-5.2, Gemini~3~Pro~Preview, and
similar proprietary systems) require valid API credentials and are not bit-for-bit
reproducible due to potential model updates by their providers.

\textbf{Third-party asset licenses.}
\autoref{tab:asset_licenses} lists the upstream sources used in benchmark construction
and their stated license information. HDLBits-derived task statements are rewritten for educational and research purposes, with source attribution retained; reference RTL and testbenches are re-authored. We did not identify an explicit license on the source website; educational use describes our purpose and is not asserted as a license grant.

\begin{table}[!ht]
\centering
\small
\caption{Upstream assets used in \benchmark construction.}
\label{tab:asset_licenses}
\resizebox{0.8\textwidth}{!}{%
\begin{tabular}{lll}
\toprule
\textbf{Source} & \textbf{Use} & \textbf{License} \\
\midrule
HDLBits~\citep{hdlbits}         & Seed problem statements (rewritten) & Not specified \\
VerilogEval~\citep{verilogeval}  & Benchmark comparison baseline        & MIT \\
RTLLM~\citep{rtllm}             & Benchmark comparison baseline        & MIT \\
Icarus Verilog~\citep{iverilog}  & Functional execution backend         & GPL-2.0 \\
Yosys~\citep{yosys}             & Synthesis validation                 & ISC \\
Verilator                       & Linting / timing validation          & LGPL-3.0 \\
\bottomrule
\end{tabular}
}
\end{table}

\textbf{Compute resources.}
Benchmark-side execution (compilation, simulation, Yosys synthesis, Verilator lint) was
run on Intel Xeon Gold 6548Y+ nodes with up to 128 CPU cores using 32 concurrent workers
per model, with a median wall-clock budget of approximately 4 seconds per problem for
generation plus execution. The full 28-model evaluation sweep required approximately
300~CPU-hours of generation time. API-based model evaluations consumed
approximately 30~million tokens across all providers; exact costs depend on
provider pricing at time of reproduction. The two Verilog-32B checkpoints share a common Verilog continued pre-training stage (approximately 30~billion tokens over the public Verilog corpus plus synthetic augmentation) that was run on 128$\times$A100 80\,GB GPUs for approximately 120 hours (40\% MFU), followed by checkpoint-specific SFT stages (approximately 2.5~million supervised examples per variant, Instruct-target vs.\ reasoning-augmented) of approximately 20 hours each on the same cluster.

\section{Prompt Templates}
\label{app:prompts}

We use one generation prompt and two judge prompts. Braced fields are filled per problem or artifact, and waveform/circuit images are attached to the multimodal judge only when they are available.

\textbf{Generation Prompt.}
\begin{lstlisting}[basicstyle=\ttfamily\scriptsize,breaklines=true]
System: You are an expert Verilog/SystemVerilog designer.
Return only valid, synthesizable RTL without explanations.

User:
Problem Description:
{problem_description}

Required Module Interface:
module {module_name}({port_specs});

Requirements:
- Return only the module code
- Use the exact module name and port list
- Match the interface exactly
- Use synthesizable Verilog/SystemVerilog
- Do not include testbench code or prose
\end{lstlisting}

\textbf{Code Judge Prompt.} The RTL-level judge receives the problem description, generated RTL, and execution status. It is instructed to be strict, to use the full 1 to 10 range, and to return JSON only. The prompt scores six dimensions, namely \texttt{correctness}, \texttt{code\_quality}, \texttt{best\_practices}, \texttt{readability}, \texttt{efficiency}, and \texttt{synthesizability}. Hard caps include compilation failure $\Rightarrow$ correctness $\leq 3$ and synthesizability $\leq 3$; simulation failure $\Rightarrow$ correctness $\leq 5$; additional rules penalize latches, blocking assignments in sequential logic, and other non-synthesizable patterns. The overall score is
\[
\begin{aligned}
S_{\mathrm{rtl}} ={}& 0.35 \times \text{correctness}
 + 0.20 \times \text{synthesizability} \\
& + 0.20 \times \text{best\_practices}
 + 0.15 \times \text{code\_quality} \\
& + 0.05 \times \text{efficiency}
 + 0.05 \times \text{readability}.
\end{aligned}
\]

\textbf{LLM Judge Prompt.} The artifact-level judge receives the problem description, generated RTL, execution status, and optional waveform and circuit-diagram images. It is likewise instructed to be strict, to use the full 1 to 10 range, and to return JSON only. The prompt scores four dimensions, namely \texttt{architecture}, \texttt{functionality}, \texttt{waveform\_analysis}, and \texttt{circuit\_structure}. Hard caps include compilation failure $\Rightarrow$ architecture $\leq 3$ and functionality $\leq 3$; simulation failure $\Rightarrow$ functionality $\leq 5$; visible waveform errors and unintended structural loops further reduce the corresponding dimensions. When images are attached, the prompt explicitly asks the judge to ground its analysis in observed transitions and structural features rather than in text-only reasoning. The overall score is
\[
\begin{aligned}
S_{\mathrm{art}} ={}& 0.40 \times \text{functionality}
 + 0.30 \times \text{architecture} \\
& + 0.20 \times \text{waveform\_analysis}
 + 0.10 \times \text{circuit\_structure}.
\end{aligned}
\]

\section{Broader Impacts}
\label{sec:broader_impacts}

\textbf{Positive impacts.}
Releasing 568 validated CC~BY~4.0 task bundles and Apache-2.0 scoring code lowers the cost of measuring LLM-generated RTL correctness—currently a manual, expert-driven step—and enables independent replication, fair cross-model comparison, and faster iteration in open hardware, education, and manually reviewed RTL workflows.

\textbf{Negative impacts.}
Stronger first-pass Verilog generation lowers the skill floor for authoring hardware logic, raising the risk of unsafe or malicious circuit design. Public benchmarks can also be gamed via benchmark-specific tuning, and LLM-judge scoring inherits judge-model biases that cross-judge evidence reduces but does not eliminate.

\textbf{Mitigations.}
The release includes a CC~BY~4.0 dataset license, Apache-2.0 evaluation code, a Responsible AI file, and intended-use guidance scoped to \emph{evaluation} rather than deployment. Training data for the two 32B checkpoints is publicly sourced and MinHash-deduplicated against the test set; we report them as calibration baselines, with separately hosted Apache~2.0 weights linked in the release appendix. Downstream safeguards, synthesis, formal verification, and human review, remain the responsibility of model providers and users.

\section{Limitations}
\label{sec:limitations}

\benchmark intentionally targets one-shot first-pass Verilog under a fixed execution and artifact-review protocol, rather than best-of-$N$ repair, tool-using agents, or downstream formal/physical-design closure. Its hardest slice is reported as L4+ because L5 contains only three expert-scale stress tests, and the benchmark is Verilog-only rather than SystemVerilog or testbench generation. The automated artifact judge is supported by expert re-annotation, cross-judge checks, and Yosys/Verilator evidence, but stricter commercial flows or larger external annotation panels could shift absolute quality and synthesizability rates. Finally, because tasks are derived from public HDL material, we audit overlap and report L3--L4+ separately, but cannot claim complete semantic decontamination from frontier-model pretraining corpora.

\newpage
\section*{NeurIPS Paper Checklist}

\begin{enumerate}

\item {\bf Claims}
    \item[] Question: Do the main claims made in the abstract and introduction accurately reflect the paper's contributions and scope?
    \item[] Answer: \answerYes{}
    \item[] Justification: The abstract and introduction frame the paper as an open benchmark and evaluation suite for first-pass Verilog coding, and the experiments, discussion, and conclusion stay within that scope; see Abstract, \S1, and \S5.

\item {\bf Limitations}
    \item[] Question: Does the paper discuss the limitations of the work performed by the authors?
    \item[] Answer: \answerYes{}
    \item[] Justification: The paper includes a dedicated Limitations section discussing one-shot evaluation, L4+/L5 coverage, Verilog-only scope, judge/backend validation, and potential training overlap; see \autoref{sec:limitations}.

\item {\bf Theory assumptions and proofs}
    \item[] Question: For each theoretical result, does the paper provide the full set of assumptions and a complete (and correct) proof?
    \item[] Answer: \answerNA{}
    \item[] Justification: The paper does not present theoretical theorems or proofs. Its core contribution is an empirical benchmark and evaluation suite.

\item {\bf Experimental result reproducibility}
    \item[] Question: Does the paper fully disclose all the information needed to reproduce the main experimental results of the paper to the extent that it affects the main claims and/or conclusions of the paper (regardless of whether the code and data are provided or not)?
    \item[] Answer: \answerYes{}
    \item[] Justification: The paper specifies the benchmark bundle format, scoring equations, prompt templates, judge settings, model list, and evaluation protocol needed to reproduce the reported comparisons, and the submission is accompanied by an open benchmark package with reproduction instructions; see \S2--\S5 and Appendix~B.

\item {\bf Open access to data and code}
    \item[] Question: Does the paper provide open access to the data and code, with sufficient instructions to faithfully reproduce the main experimental results, as described in supplemental material?
    \item[] Answer: \answerYes{}
    \item[] Justification: The E\&D submission is accompanied by an open release package containing the benchmark bundles, evaluation harness, prompt templates, aggregate results, and reproduction instructions. The smoke test is not a full rerun; calibration weights are linked separately, and exact generation/judging reproduction requires matching model revisions and the stated protocol (\autoref{app:release}).

\item {\bf Experimental setting/details}
    \item[] Question: Does the paper specify all the training and test details (e.g., data splits, hyperparameters, how they were chosen, type of optimizer) necessary to understand the results?
    \item[] Answer: \answerYes{}
    \item[] Justification: The paper describes the evaluation models, decoding setup, prompts, judges, benchmark levels, and the training setup for the Verilog-32B baselines at the level needed to interpret the results; see \S4 and \S5.

\item {\bf Experiment statistical significance}
    \item[] Question: Does the paper report error bars suitably and correctly defined or other appropriate information about the statistical significance of the experiments?
    \item[] Answer: \answerYes{}
    \item[] Justification: 95\% bootstrap confidence intervals (10{,}000 resamples over per-problem combined scores) are reported for all 28 evaluated models on the headline combined score (\autoref{tab:bootstrap_ci} and \autoref{tab:full_bootstrap_ci}); judge-swap stability is reported as Spearman $\rho$ (\autoref{tab:weight_sensitivity}, \autoref{tab:judge_validation}); and the artifact-quality vs.\ synthesis/lint result is accompanied by Fisher's exact test ($p < 10^{-11}$). Per-run variance from decoding is not reported because all model evaluations use greedy decoding with a single sample per problem.

\item {\bf Experiments compute resources}
    \item[] Question: For each experiment, does the paper provide sufficient information on the computer resources (type of compute workers, memory, time of execution) needed to reproduce the experiments?
    \item[] Answer: \answerYes{}
    \item[] Justification: Benchmark-side compute (CPU type, core count, wall-clock budget per problem), total sweep CPU-hours, approximate API token consumption, and Verilog-32B training hardware are reported in the ``Compute resources'' paragraph of Appendix~B. Closed-API costs are given as approximate ranges because exact pricing depends on provider rate cards at time of reproduction.
    
\item {\bf Code of ethics}
    \item[] Question: Does the research conducted in the paper conform, in every respect, with the NeurIPS Code of Ethics \url{https://neurips.cc/public/EthicsGuidelines}?
    \item[] Answer: \answerYes{}
    \item[] Justification: The work evaluates models on benchmark tasks derived from public or open-source technical material and does not involve personal data collection or deployment to end users. We have reviewed the NeurIPS Code of Ethics and are not aware of any conflict with it.

\item {\bf Broader impacts}
    \item[] Question: Does the paper discuss both potential positive societal impacts and negative societal impacts of the work performed?
    \item[] Answer: \answerYes{}
    \item[] Justification: \autoref{sec:broader_impacts} (Broader Impacts) discusses both the positive role of improved first-pass Verilog generation for hardware development and the misuse risk of unsafe, unauthorized, or dual-use hardware logic, along with the concrete mitigations included in the benchmark release (license, RAI document, intended-use guidance, MinHash deduplication for the calibration baselines).
    
\item {\bf Safeguards}
    \item[] Question: Does the paper describe safeguards that have been put in place for responsible release of data or models that have a high risk for misuse (e.g., pre-trained language models, image generators, or scraped datasets)?
    \item[] Answer: \answerYes{}
    \item[] Justification: The public release includes task bundles and evaluation code; the two 32B calibration checkpoints are separately hosted as IndustrialCoder and IndustrialCoder-Thinking under Apache~2.0, with direct links in \autoref{app:release}. intended-use and out-of-scope-use guidance is documented in \texttt{RAI.md} bundled with the public code and dataset repositories (\autoref{app:release}). Exact and near-duplicate training examples were removed against the benchmark test set with MinHash deduplication, and neither checkpoint was fine-tuned on private or restricted corpora. Potential misuse (generation of unsafe hardware logic) is discussed in \autoref{sec:broader_impacts}; see \autoref{sec:model_training} and \autoref{app:release} for checkpoint provenance.

\item {\bf Licenses for existing assets}
    \item[] Question: Are the creators or original owners of assets (e.g., code, data, models), used in the paper, properly credited and are the license and terms of use explicitly mentioned and properly respected?
    \item[] Answer: \answerYes{}
    \item[] Justification: All upstream assets used in benchmark construction are credited with their license terms in \autoref{tab:asset_licenses} in Appendix~B. The released task bundles use CC~BY~4.0; evaluation code and the separately hosted calibration weights use Apache~2.0. Cited prior benchmarks (VerilogEval, RTLLM, VGen, HDLBits) are used only for comparison, not as released assets. Toolchain software (Icarus Verilog~GPL-2.0, Yosys~ISC, Verilator~LGPL-3.0) is listed in the same table.

\item {\bf New assets}
    \item[] Question: Are new assets introduced in the paper well documented and is the documentation provided alongside the assets?
    \item[] Answer: \answerYes{}
    \item[] Justification: The benchmark assets are documented via a structured dataset card (\texttt{DATASET\_STRUCTURE.md}), evaluated-tier mapping (\texttt{evaluated\_tiers.csv}), machine-readable Croissant metadata (\texttt{croissant.json}), and a Responsible AI file (\texttt{RAI.md}), all included in the public release. Dataset bundles use CC~BY~4.0, while evaluation code and separately hosted calibration weights use Apache~2.0, and the bundle schema, scoring equations, prompt templates, and evaluation pipeline are described in \S2--\S5 and Appendix~B.

\item {\bf Crowdsourcing and research with human subjects}
    \item[] Question: For crowdsourcing experiments and research with human subjects, does the paper include the full text of instructions given to participants and screenshots, if applicable, as well as details about compensation (if any)? 
    \item[] Answer: \answerNA{}
    \item[] Justification: The paper does not report a crowdsourcing study or a human-subjects experiment; it includes only a small expert consistency audit on model outputs.

\item {\bf Institutional review board (IRB) approvals or equivalent for research with human subjects}
    \item[] Question: Does the paper describe potential risks incurred by study participants, whether such risks were disclosed to the subjects, and whether Institutional Review Board (IRB) approvals (or an equivalent approval/review based on the requirements of your country or institution) were obtained?
    \item[] Answer: \answerNA{}
    \item[] Justification: The submission does not include a human-subjects experiment that studies participant behavior or collects participant data; the expert audit is limited to rubric-based scoring of model outputs.

\item {\bf Declaration of LLM usage}
    \item[] Question: Does the paper describe the usage of LLMs if it is an important, original, or non-standard component of the core methods in this research? Note that if the LLM is used only for writing, editing, or formatting purposes and does \emph{not} impact the core methodology, scientific rigor, or originality of the research, declaration is not required.
    \item[] Answer: \answerYes{}
    \item[] Justification: LLMs are central to the benchmarked systems and to the judge-based quality assessment, and their role is described throughout the paper, especially in \autoref{sec:eval_method} (evaluation suite), \autoref{sec:model_training} (reference baselines), and \autoref{sec:analysis} (judge validation).

\end{enumerate}

\end{document}